\documentclass[sigconf,nonacm]{acmart}

\setcopyright{none}

\usepackage{multirow}
\usepackage{algorithm}
\usepackage[noend]{algorithmic}
\usepackage{listings}
\usepackage[capitalise,noabbrev]{cleveref}
\usepackage{array}
\usepackage{url}

\newcommand{\figbox}[3]{\fbox{\parbox[c][#2][c]{\dimexpr#1-2\fboxsep-2\fboxrule\relax}{\centering\footnotesize\itshape #3}}}
\newcommand{\fig}[4]{\IfFileExists{Figures/#1.pdf}{\includegraphics[width=#2]{Figures/#1.pdf}}{\IfFileExists{Figures/#1.png}{\includegraphics[width=#2]{Figures/#1.png}}{\figbox{#2}{#3}{#4}}}}
\newcolumntype{L}[1]{>{\raggedright\let\newline\\\arraybackslash\hspace{0pt}}m{#1}}
\newcolumntype{C}[1]{>{\centering\let\newline\\\arraybackslash\hspace{0pt}}m{#1}}

\newcommand{\sys}{EvictOnce}
\newcommand{\sysS}{EvictOnce-S}
\newcommand{\pkd}{Ours\,+\,KeyDiff (Page)}
\newcommand{\pukd}{Ours\,+\,KeyDiff (PU)}
\newcommand{\sacc}{SACC}

\newcommand{\llamaE}{Llama 3.1 8B Instruct}
\newcommand{\llamaS}{Llama 3.2 1B Instruct}
\newcommand{\llamaT}{Llama 3.2 3B Instruct}
\newcommand{\qE}{Qwen3 8B}
\newcommand{\qS}{Qwen3 1.7B}


\begin{document}

\title{Knock! Knock! Nobody Home: KV Pages Evicted for Good, Revealing Only Length}

\author{Shreyan Ghosh}
\authornote{Corresponding author.}
\affiliation{%
  \institution{Independent Researcher}
  \country{India}}
  \email{shreyan.jpg@gmail.com}

\author{Priyanshu Tyagi}
\affiliation{%
  \institution{IIT Roorkee}
  \city{Roorkee}
  \country{India}}
  \email{priyanshu25tyagi@gmail.com}

\author{Sparsh Mittal}
\authornotemark[1]
\affiliation{%
  \institution{IIT Roorkee}
  \city{Roorkee}
  \country{India}}
  \email{sparsh0mittal@gmail.com}

\renewcommand{\shortauthors}{Ghosh, Tyagi and Mittal}

\begin{abstract}
Serving systems store the key-value (KV) cache of a large language model in fixed-size pages, and memory is reclaimed only when a whole page is empty and will never be read again. Eviction methods, however, are compared by how many tokens they keep. This paper connects the two via a single property of the eviction score. If the score of a page is computed from that page's keys alone, then a policy that decides online with a fixed capacity keeps exactly the set that a policy with full hindsight would keep. Each decision is therefore final, and the evicted page can return to the allocator at once, with nothing copied and nothing kept for recall. We prove this property, use it to classify 14 eviction scores, and measure each class on three models from 1.7B to 8B parameters: online decisions cost query-dependent scores up to 46.15 accuracy points and our page scores at most 1.54. We then assign a single score to each page across all layers and heads, because vLLM shares a single block table among them and per-head eviction returns at most 1.25\% of pages. Our system, EvictOnce, adds this score to vLLM in 368 lines of Python, without new kernels or a new memory layout. It reproduces stock vLLM token-for-token when eviction is off, runs 1.45 to 1.68 times as many requests in the same KV memory, and increases output throughput by 1.17 to 1.39 times. Fixed function units for scoring, eviction, and page summaries are bit-exact on a Kria KV260 board, and after placement the summary unit closes at 6.0~ns in 0.345~mm$^2$ on Nangate45. The same property limits what a request's memory usage reveals. When eviction depends on content, the number of KV pages a request occupies identifies its document among 100 candidates in 91.5\% to 99.4\% of 78{,}944 real inputs for SnapKV, DropKV, and AdaKV, and a single repeated token raises DiffKV's memory usage by 43\% over a typical document. We prove, and confirm on 6{,}928 requests in vLLM, that in decide mode the page count of EvictOnce depends solely on the prompt length.
\end{abstract}


\maketitle

\section{Introduction}\label{sec:intro}

Each token adds a key and a value vector to every layer and KV head, so the KV cache grows linearly with context and soon bounds how many requests a GPU can serve. Production engines such as vLLM split this cache into fixed pages that are handed out as requests grow~\cite {kwon2023vllm}. A large body of work shrinks the cache by eviction: H2O, SnapKV, TOVA, StreamingLLM, AdaKV, KeyDiff, Expected Attention and norm based scores all decide which tokens to drop~\cite{zhang2023h2o,li2024snapkv,oren2024tova,xiao2024streamingllm,devoto2024l2norm,feng2024adakv,park2025keydiff,devoto2025expectedattention}. These methods are compared at a matched number of kept tokens.

\begin{figure}[b]
\centering
\fig{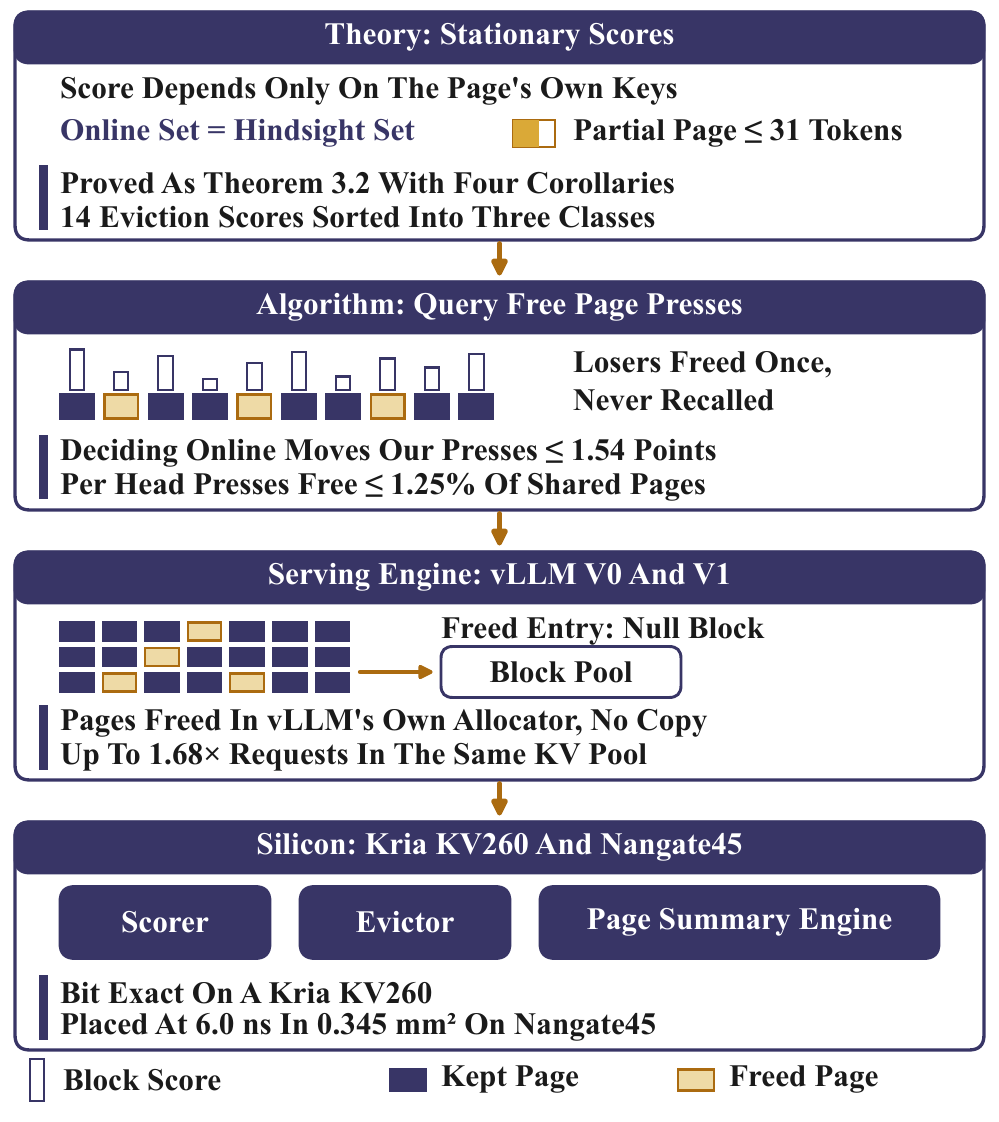}{0.9\columnwidth}{3.4in}{}
\caption{The chain this paper follows. Page-local scores make evictions final (\cref{sec:theory}). vLLM can then hand the page back at once (\cref{sec:vllm}), small units beside the cache compute the scores (\cref{sec:design}), and the number of pages a request holds depends on its length alone (\cref{sec:security}).}
\label{fig:overview}
\end{figure}

\textbf{Kept tokens are not saved memory.} A page allocator can reuse a page only when every token on it has been dropped and no later decision will ask for those tokens back. Neither condition follows from a matched token count. When \llamaE{} keeps half of its tokens, four of the eight token presses in \cref{fig:motivation} that rank by a score leave every page of every KV head partly occupied. AdaKV combined with DropKV does best and still empties only 20.58\% of the pages (\cref{fig:motivation}). vLLM and SGLang make it worse. They keep one block table per request, so a page is reusable only if every head in every layer evicts it. Under this table, the per-head presses we measured emptied between 0.00\% and 1.25\% of the pages (\cref{sec:shared}).

\textbf{A score that never changes.} We ask what a score needs for an evicted page to stay unwanted. When the score of a page is a function of the keys stored in that page, the score is fixed once the page is written, and we call it \emph{stationary}. \Cref{thm:online} shows that with a stationary score and a fixed capacity, the online policy ends with the same set as the hindsight policy. No evicted page is ever preferred later, so the engine may release it immediately, with no compaction, no store for recall, and no attention weights. Any fixed combination of stationary scores stays stationary. One score per page, pooled over every layer and KV head, therefore keeps the guarantee and matches a shared block table. To our knowledge, prior KV cache work does not state this equivalence, does not price online decisions class by class, and does not measure how much memory per head eviction frees under a shared table.

\textbf{What the page count says.} Other tenants can also observe memory use. vLLM publishes how much of its KV pool is in use\footnote{The metric \texttt{vllm:kv\_cache\_usage\_perc}, \url{https://docs.vllm.ai/en/stable/usage/metrics/}}, the scheduler admits and preempts requests by it, and the time of a decode step rises with it. If eviction depends on the content of a prompt, so does the number of pages left, and that number carries information about the prompt. We measure this directly: given the per-head page count, an observer finds the right document among 100 candidates in 91.5\% to 99.4\% of 78{,}944 real inputs for SnapKV, DropKV and AdaKV. A stationary page score with a fixed keep ratio frees a number of pages set by the prompt length, and \cref{prop:decide} turns this into a guarantee for our system.

\textbf{EvictOnce.} Our system has four block norm presses (\cref{sec:press}) and \pkd{}, a page version of KeyDiff (\cref{sec:classes}), and each can take a page uniform (PU) form (\cref{sec:pu}). In decide mode (the default), it selects once at the end of prefill. In \sysS{}, it selects after each prefill step and frees pages while the prompt is still arriving (\cref{sec:vllm}). The contributions are the following.

1. \textbf{Theory.} Online selection under a stationary score equals hindsight selection, up to one partial page that moves at most 31 tokens per KV head (\cref{thm:online}, \cref{cor:boundary}). We prove that the evictor with two pools reaches the same set (\cref{lem:pools}) and place 14 scores, 12 published and two ours, into three classes (\cref{tab:taxonomy}). A designer can place a new score in a class before any engine work. Pages of the middle class can be ranked exactly from small stored summaries.

2. \textbf{A three-way accuracy test.} Our streaming accuracy check (\sacc{}) compares three runs of every press on identical rows: offline with hindsight, online with final decisions, and online with prefill that sees only the kept past. Final online decisions cost query-dependent presses up to 46.15 points, while our block presses change by 1.54 points or less.

3. \textbf{Page presses without queries.} A 32 token block is scored by the mean norm of its keys. The sink block and the two newest blocks always stay, and the rest come from the high tail, the low tail, or both. A tail rule is chosen per model for one setting and held constant across all other settings.

4. \textbf{One decision per page.} PU scores keep the online guarantee and let a shared block table release half of a context's pages.

5. \textbf{Serving.} Our engine maintains per-head pages. Page presses double request capacity at half the tokens without data movement, whereas token presses require 15{,}229~MiB of copying. In vLLM, \sys{} makes the same page decision as a separate reference implementation in 99.64\% to 99.93\% of cases and serves 1.45 to 1.68 times as many requests at once. \sysS{} keeps prefill within a proven page bound, 82 pages against 128 at 4K tokens.

6. \textbf{Hardware.} High-level synthesis (HLS) units for scoring, eviction and page summaries reproduce the C model exactly on a Kria KV260 for keys taken from nine models, and a register transfer level (RTL) version of the summary unit closes at 6.0~ns after placement (6.1~ns after routing) in 0.345~mm$^2$ on Nangate45.

7. \textbf{Privacy of the page count.} We define an observer of memory use, prove that \sys{}'s page count reveals the length and nothing else, and measure the leak of other presses and engines by identification, coarse readings, step time, memory inflation, length buckets, and the effect of eviction on prompt injection and on following instructions.
\section{Why Kept Tokens Are the Wrong Unit}\label{sec:background}

\subsection{Pages, Blocks and Presses}
With grouped query attention, a group of query heads shares one KV head. vLLM stores these vectors in pages of fixed size and gives each request a table that maps its token positions to pages~\cite{kwon2023vllm}. All pages in this paper hold 32 tokens. We use \emph{block} for the part of a page that belongs to one KV head of one layer, and \emph{press}, the term of the kvpress library~\cite{kvpress}, for an eviction method. Presses differ in what their score reads: the key alone~\cite{devoto2024l2norm}, the attention of recent queries~\cite{zhang2023h2o,li2024snapkv,oren2024tova}, a prediction of future queries~\cite{devoto2025expectedattention}, or a statistic over the context~\cite{park2025keydiff}. They are usually compared at a single compression ratio, which determines how many tokens are kept per head.

\subsection{Scattered Tokens Hold Whole Pages}
\begin{figure}[t]
\centering
\fig{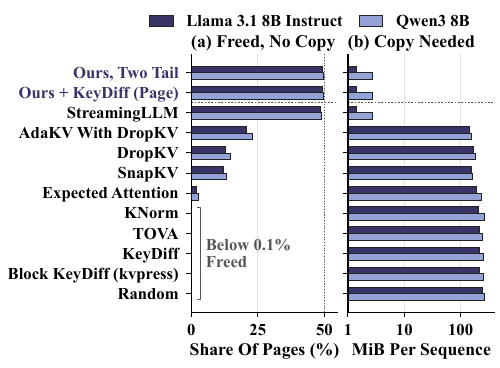}{0.8\columnwidth}{2.75in}{}
\caption{Same tokens kept, different memory freed. Llama 3.1 8B Instruct and Qwen3 8B, half the tokens, 40 RULER 4K rows per model, 32 token pages. (a) Fraction of dense pages that become empty without copying, with 50\% as the best possible. (b) Data copied by a press to free the remaining pages: 141.9 to 218.6~MiB per sequence for the published token presses on \llamaE{} and 156.3 to 263.2~MiB on \qE{}, against 1.4 and 2.7~MiB for our page presses.}
\label{fig:motivation}
\end{figure}

Two presses can keep the same number of tokens and still occupy very different memory, because a page stays allocated while any of its tokens survives (\cref{fig:motivation}). Write $\rho$ for the fraction of dense pages that remain allocated after eviction. A pool of fixed size then holds $1/\rho$ times as many sequences as without eviction. On \llamaE{} at half the tokens, our block press leaves 50.83\% of the pages allocated and frees the rest where they lie, so $1/\rho$ is close to 2. A press that scatters its tokens keeps $\rho$ near one and gains nothing unless the engine moves the survivors into fresh pages. kvpress itself keeps a mask per head over a cache of fixed size, as also noted in recent work~\cite{trustmass}. \Cref{sec:serving} measures the gap in a serving engine.

\subsection{A Table Shared by All Heads}\label{sec:shared}
\begin{figure}[h]
\centering
\fig{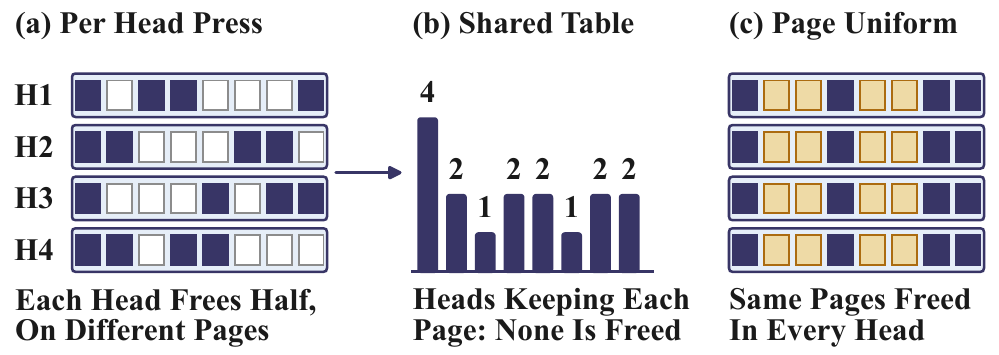}{0.85\columnwidth}{1.55in}{}
\caption{Why per-head eviction frees nothing in a shared table. (a) Every head drops half of its blocks, each a different half. (b) For each page, the number of heads still using it, which is never zero. (c) A page uniform score drops the same pages across every layer and head.}
\label{fig:shared}
\end{figure}

vLLM~\cite{kwon2023vllm} and SGLang~\cite{zheng2024sglang} keep no table per head. One slot of a request's table stands for a token position in every layer and KV head, so a page is free only when every head in every layer evicts it. Heads rarely agree, so a press that removes half of each head's blocks can leave every page in use (\cref{fig:shared}). \Cref{tab:shared} counts this effect on the masks the presses produce. Such an engine requires a single keep-or-drop decision per page, and \cref{sec:pu} provides one that preserves the guarantee in \cref{sec:theory}.

\begin{table}[t]
\centering
\caption{Share of 32 token pages that become empty without copying, by the granularity at which emptiness is counted. Ratio 0.5, 8 RULER 4K rows per model, ranges over \llamaE{}, \qS{} and \qE{} and over the presses grouped in a row. ChunkKV shares its chunks across the heads of a single layer. StreamingLLM shares its positions across the entire model.}
\label{tab:shared}
\footnotesize
\setlength{\tabcolsep}{3pt}
\begin{tabular*}{\columnwidth}{@{\extracolsep{\fill}}L{3.0cm}ccc@{}}
\toprule
Press & Each Head (\%) & Each Layer (\%) & One Table (\%) \\
\midrule
Ours: keep low, two tail, $h{=}0.25$, keep high & 49.2 to 49.6 & 3.9 to 36.4 & 0.0 to 1.3 \\
\pkd{} & 49.2 to 49.6 & 19.2 to 21.9 & 0.0 \\
StreamingLLM & 48.3 to 48.7 & 48.3 to 48.7 & 48.3 to 48.7 \\
ChunkKV, chunks of 32 & 50.0 to 50.4 & 50.0 to 50.4 & 5.2 to 10.5 \\
PagedEviction, blocks of 32 & 49.2 to 49.6 & 18.0 to 24.6 & 0.0 \\
PagedEviction, tokens & 0.0 & 0.0 & 0.0 \\
DropKV, AdaKV with DropKV & 12.9 to 22.9 & 0.0 to 0.3 & 0.0 \\
SnapKV & 12.2 to 16.3 & 0.0 to 0.2 & 0.0 \\
Expected Attention & 1.7 to 12.5 & 0.0 & 0.0 \\
KNorm, TOVA, KeyDiff, kvpress Block KeyDiff, random & 0.0 to 0.1 & 0.0 & 0.0 \\
\bottomrule
\end{tabular*}
\end{table}

\subsection{Online Decisions and Readmission}
Long prompts are prefilled chunk by chunk, and decoding adds one token at a time, so an engine must evict before it has seen the rest of the context. A method that may later want to retrieve an evicted token has two options: park evicted pages in slower memory and fetch them when needed~\cite{wakekv}, or accept that its online choice differs from its offline one. Scores driven by the latest queries shift with every chunk. In our runs on GPT-2 (124M), with capacity that grows with context, between 27.61\% (L2 norm) and 37.82\% (SnapKV) of evicted tokens were taken back. With a fixed score and a capacity that does not grow, nothing is ever taken back, as \cref{sec:theory} proves.

\subsection{Scores That Read Only Keys}
FlashAttention never materializes attention probabilities~\cite{dao2022flashattention,dao2024flashattention2}, so any score built on them costs an additional pass over the cache. A score that reads only keys has no such cost and can be computed where keys are written, for example in the memory controller (\cref{sec:design}). Independence from queries has a second effect, studied in \cref{sec:security}: the number of pages a request keeps no longer depends on the prompt.
\section{Final Decisions from Fixed Scores}\label{sec:theory}

\subsection{Model of an Eviction Policy}
We treat the cache of one KV head as a stream of \emph{items}, either single tokens or 32-token blocks, that are written once and never modified. Let $\mathcal{A}(t)$ be the items written up to time $t$, and let $s_i(t)$ be the score of item $i$ at time $t$. A fixed total order, such as position, breaks ties. The cache holds at most $C$ items. Some items must stay regardless of score, namely the attention sink and the newest blocks, and they form the protected set $F(t) \subseteq \mathcal{A}(t)$ with $|F(t)| \le C$. The remaining capacity, $k(t) = C - |F(t)|$, is free.

Two policies use the same score and capacity. The \emph{online} policy runs at decision times, for instance after each prefill chunk. Its candidates are the unprotected items it has kept together so far, along with the unprotected items that have arrived since its previous decision. It retains $F(t)$ plus the $k(t)$ highest scoring candidates and discards the others for good. The \emph{hindsight} policy runs once, at time $T$, with access to everything: it retains $F(T)$ plus the $k(T)$ highest scoring items of $\mathcal{A}(T) \setminus F(T)$.

\begin{definition}[Stationary score]
A score is stationary when, for every item $i$, $s_i(t)$ is the same at every time $t$ after $i$ was written.
\end{definition}

A score read from the item's stored state is stationary. Examples are our block score (\cref{sec:press}), the key norm of KNorm, the value-to-key norm ratio of PagedEviction~\cite{pagedeviction}, and retention scores that a small network predicts from a token's own state~\cite{trimkv,locret}. A score that reads a window of queries, attention over the present context, or any statistic of the present context is not stationary, because the context keeps changing.

\begin{table*}[t]
\centering
\caption{Fourteen eviction scores, ordered by class. Pages: fraction of dense 32-token pages emptied without copying on \llamaE{} at ratio 0.5 (40 RULER 4K rows). Online cost: offline accuracy minus decide accuracy at the same kept share, in points, on \qS{} (RULER 4K, 260 rows, \sacc{}). A negative cost means the online run scored higher. n.m.: not measured. The three-way test requires a fixed number of kept tokens per KV head, which AdaKV with DropKV lacks. kvpress Block KeyDiff was not run in \sacc{}.}
\label{tab:taxonomy}
\footnotesize
\setlength{\tabcolsep}{7pt}
\begin{tabular}{p{0.27\textwidth}L{5.4cm}cccc}
\toprule
Press & What the Score Reads & Needs Queries & Class & Pages (\%) & Online Cost \\
\midrule
Ours, block norm (keep low, two tail, calibrated) & mean key norm over its own block & no & (i) & 49.17 & 0.23 \\
StreamingLLM~\cite{xiao2024streamingllm} & position only, sink plus recent window & no & (i) & 48.33 & 0.00 \\
KNorm~\cite{devoto2024l2norm} & norm of its own key & no & (i) & 0 & 0.00 \\
PagedEviction, tokens~\cite{pagedeviction} & its own value norm over key norm & no & (i) & 0 & 0.00 \\
PagedEviction, blocks of 32~\cite{pagedeviction} & the same ratio, averaged over its block & no & (i) & 49.17 & $-0.08$ \\
\pkd{} (\cref{eq:summary}) & KeyDiff score, averaged over its block & no & (ii) & 49.17 & 0.15 \\
KeyDiff~\cite{park2025keydiff} & cosine to the context's mean key & no & (ii) & 0 & $-1.15$ \\
kvpress Block KeyDiff & KeyDiff over kept tokens plus each new 128 token block & no & (ii) & 0 & n.m. \\
SnapKV~\cite{li2024snapkv} & attention from a window of recent queries & yes & (iii) & 12.04 & 2.31 \\
ChunkKV, chunks of 32~\cite{chunkkv} & the same attention, pooled over each chunk & yes & (iii) & 50.00 & 0.69 \\
TOVA~\cite{oren2024tova} & attention from the latest query & yes & (iii) & 0 & 31.92 \\
Expected Attention~\cite{devoto2025expectedattention} & attention of predicted future queries & yes & (iii) & 1.82 & $-2.08$ \\
DropKV~\cite{dropkv} & effect on the output, from queries and values & yes & (iii) & 12.83 & 18.08 \\
AdaKV with DropKV~\cite{feng2024adakv,dropkv} & DropKV with kept shares shifted between heads & yes & (iii) & 20.58 & n.m. \\
\bottomrule
\end{tabular}
\end{table*}

\subsection{The Online Set Equals the Hindsight Set}

\begin{theorem}[Online eq{}uals hindsight]\label{thm:online}
Assume a stationary score, a free capacity $k(t)$ that never increases, and protection that, for each item, covers at most one time interval beginning when the item is written. Then the online set and the hindsight set coincide at every decision time $T$.
\end{theorem}

\begin{proof}
Induction over decision times. The claim to carry forward is that, at decision time $t$, the unprotected part of the online set is made of the $k(t)$ best items in $\mathcal{A}(t)\setminus F(t)$. At the first decision, the online policy sees every item, so the claim holds. At a later time $t$, consider an unprotected item $x \in \mathcal{A}(t)$ that is not among the candidates. The online policy discarded $x$ at an earlier time $t''$, and at that moment $k(t'')$ unprotected items outranked it. All of them still exist at time $t$, their scores have not moved, and none can be protected again, since protection never returns after it ends. Hence, at least $k(t'') \ge k(t)$ unprotected items outrank $x$ at time $t$, so $x$ does not belong to the best $k(t)$. Every item that hindsight would keep is therefore a candidate, and the online selection over candidates equals the selection over all items. Setting $t = T$ gives the theorem.
\end{proof}

\begin{figure}[b]
\centering
\fig{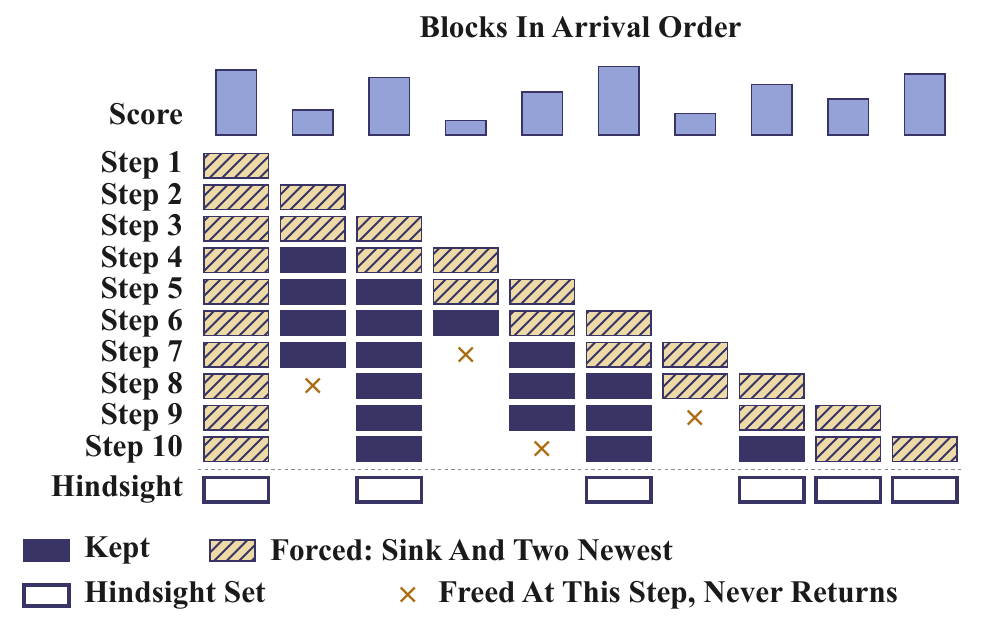}{0.85\columnwidth}{2.08in}{}
\caption{The induction for one KV head. When a block is discarded, $k$ unprotected blocks outrank it. Those blocks never leave and never change score, so the discarded block can never climb back. A last block that is only partly filled can shift the count once (\cref{cor:boundary}).}
\label{fig:theorem}
\end{figure}

The theorem says nothing about how accurate the kept set is. It only says that waiting would not have changed it. \Cref{fig:theorem} illustrates the induction on one KV head.

\begin{corollary}[Whole pages]\label{cor:page}
If the score is equal for all tokens of a block and the capacity counts whole blocks, the kept set of every KV head is a union of whole blocks plus at most one partial block where the capacity runs out. All other pages can be freed without moving data.
\end{corollary}

\begin{corollary}[Partial last block]\label{cor:boundary}
Our presses protect the first block and the two newest blocks. While every decision covers only whole blocks, the protected count is constant and \cref{thm:online} holds. When the context ends within a block, the most recently protected block is partial, and the free capacity grows by fewer than 32 tokens. For each KV head, the two sets disagree on at most 31 tokens, counted either way, and coincide when $T$ is a multiple of 32.
\end{corollary}

\begin{proof}
Let $t_0$ be the last decision before the context ends at $T$. By \cref{thm:online}, the online set at $t_0$ is the hindsight set at $t_0$. At $T$ the free capacity rises from $k(t_0)$ to $k(T) = k(t_0) + \delta$, with $\delta < 32$ tokens. Every item discarded before $t_0$ was outranked by $k(t_0)$ items, so hindsight at $T$ can prefer at most $\delta$ tokens of discarded items over items the online policy keeps. So the sets disagree on at most $\delta \le 31$ tokens either way, and on none when $\delta = 0$.
\end{proof}

\textbf{Ties.} The proof uses a tie order that does not change with the candidate set. Our block press sorts with a stable sort on the block index, which yields this order.

\textbf{Two pools.} Our presses do not keep only the best blocks. They keep the $K_{\mathrm{hi}}$ highest and the $K_{\mathrm{lo}}$ lowest scoring unprotected blocks, with $K_{\mathrm{hi}} + K_{\mathrm{lo}} = k$, and the hardware evictor of \cref{sec:design} selects them with two bounded pools.

\begin{lemma}[Two pools reach the two tail set]\label{lem:pools}
Offer every unprotected block once, in arrival order, to a pool that keeps the $K_{\mathrm{hi}}$ highest scores seen and to a pool that keeps the $K_{\mathrm{lo}}$ lowest. Free a block when it is in neither pool. With a stationary score, the blocks still held at the end are exactly the $K_{\mathrm{hi}}$ highest and the $K_{\mathrm{lo}}$ lowest of all offered blocks, and no freed block would be selected later.
\end{lemma}

\begin{proof}
A pool of the highest $K_{\mathrm{hi}}$ scores holds, after each offer, the top $K_{\mathrm{hi}}$ of everything offered so far, because scores do not change and the pool keeps the better of each pair it compares. Its lowest member can only rise over time. A block pushed out of this pool is below $K_{\mathrm{hi}}$ blocks that stay at least as high forever, so it never reenters the top $K_{\mathrm{hi}}$. The argument for the low pool is symmetric. A block that has left both pools is outside both final tails, so freeing it is final, and the blocks left in either pool form the two tail sets over all offered blocks.
\end{proof}

\subsection{Three Classes of Scores}\label{sec:classes}
Scores that are not stationary fall into two further groups, and the grouping matters for where the score can be computed (\cref{tab:taxonomy}).

\textbf{Class (i): stationary.} \Cref{thm:online} applies. A memory controller can score a page once, when it is written, and decide once.

\textbf{Class (ii): summary separable.} The score of item $i$ is $g(\boldsymbol{\mu}_i, \mathbf{A}(t))$, where $\boldsymbol{\mu}_i$ is a fixed summary of $i$ and $\mathbf{A}(t) = \sum_{j \in \mathcal{A}(t)} n_j \boldsymbol{\mu}_j$ is the weighted sum of all summaries present. $\mathbf{A}$ drifts, so online and hindsight may differ. Ranking, however, needs only the stored summaries, not the keys. KeyDiff~\cite{park2025keydiff} scores token $t$ by $-\cos(k_t, a)$, with $a$ the mean of the unit keys present. Averaged over a block, it becomes \pkd{}. Let $n_b$ be the number of tokens in block $b$ and $\boldsymbol{\mu}_b = \frac{1}{n_b}\sum_{t \in b} k_t/\lVert k_t\rVert$ its mean unit key. Then
\begin{equation}
s_b = -\frac{\boldsymbol{\mu}_b \cdot \mathbf{A}}{\lVert \mathbf{A} \rVert}, \qquad \mathbf{A} = \sum\nolimits_b n_b\, \boldsymbol{\mu}_b . \label{eq:summary}
\end{equation}
Taking the dot product of $\mathbf{A} = \sum_b n_b \boldsymbol{\mu}_b$ with $\mathbf{A}$ gives $\lVert\mathbf{A}\rVert^2 = \sum_b n_b\,(\boldsymbol{\mu}_b\cdot\mathbf{A})$. The products $d_b = \boldsymbol{\mu}_b\cdot\mathbf{A}$ therefore supply both the ranking and the normalization. A stored summary holds $D$ float32 values and a count, 528 bytes at $D=128$, which is 6.4\% of the float16 keys of the page.

\textbf{Class (iii): query dependent.} The score reads queries or attention weights. Online and hindsight can differ in either direction, and an engine must keep a way to recall tokens or live with the online choice.

\subsection{One Score per Page}\label{sec:pu}
Let $s_{\ell h}(b)$ be the block score of page $b$ in layer $\ell$ and KV head $h$. A \emph{page uniform} score is $s(b) = f\big(\{s_{\ell h}(b)\}_{\ell,h}\big)$ for a fixed function $f$, and every layer and head keeps the pages chosen by $s$.

\begin{corollary}[Page uniform scores]\label{cor:pu}
If every $s_{\ell h}$ is stationary, so is $s$. Treating pages as items, \cref{thm:online} gives equal online and hindsight page sets, and every page outside the set can be freed from a block table common to every layer and KV head, apart from the partial page of \cref{cor:boundary}.
\end{corollary}

\begin{proof}
$s(b)$ is a fixed function of quantities read from page $b$ alone, and those quantities never change after the page is written.
\end{proof}

We use the mean log norm,
\begin{equation}
s(b) = \frac{1}{LH}\sum\nolimits_{\ell,h} \log m_{\ell h}(b), \label{eq:pu}
\end{equation}
where $m_{\ell h}(b)$ is the mean L2 norm of the keys of page $b$ in layer $\ell$ and KV head $h$, and $LH$ is the product of the layer count and the KV head count. Taking logarithms removes the effect of scale. If all keys of one head are multiplied by $\alpha > 0$, every page gains the same constant $\log\alpha/(LH)$, so the order of pages is unchanged, and no head can dominate the vote through large norms. Running the block rule of \cref{sec:press} once on $s$ gives PU keep low, PU two tail, and PU $h{=}0.25$.

For class (ii), the summary engine of \cref{sec:design} outputs $d_{\ell h}(b)$ for every page. Define $\kappa_{\ell h}(b) = -d_{\ell h}(b)/\lVert \mathbf{A}_{\ell h}\rVert$, with $\lVert \mathbf{A}_{\ell h}\rVert^2 = \sum_b n_b\, d_{\ell h}(b)$ from the identity above, and average, $\bar\kappa(b) = \frac{1}{LH}\sum_{\ell,h} \kappa_{\ell h}(b)$. The host needs only the engine's outputs. Each $\kappa_{\ell h}$ lies in $[-1,1]$, since an average of unit vectors cannot be longer than one, so again no head dominates. We call this score \pukd{}. It is not stationary, \cref{cor:pu} does not cover it, and \cref{sec:pueval} measures it.

\subsection{Freeing Pages During Prefill}
A serving engine fills a prompt of $T$ tokens in steps of at most $c$ tokens. Let \sysS{} decide after each step that fills a block, based on the blocks completed so far. A block still being filled waits for the next decision, and the last decision, at $T$, covers every token. Let $C$ be the number of context tokens to keep, and write $\lceil x \rceil_{32}$ for $\lceil x/32 \rceil$.

\begin{corollary}[Prefill memory bound]\label{cor:stream}
With a stationary page uniform score, \sysS{} finishes prefill holding the hindsight page set for the scores it computed, up to the partial page in \cref{cor:boundary}, for any choice of step lengths. At no time during prefill does a request hold more context pages than
\begin{equation}
P_{\mathrm{S}} = \lceil C \rceil_{32} + \lceil c \rceil_{32} + 2, \label{eq:prefillpeak}
\end{equation}
while without eviction it reaches $\lceil T \rceil_{32}$.
\end{corollary}

\begin{proof}
Wherever a step ends, each decision before $T$ covers whole blocks only. The protected count therefore stays fixed until $T$, and \cref{thm:online} and \cref{cor:pu} hold at each decision. After such a decision, the kept tokens, at most $C$, take at most $\lceil C\rceil_{32}$ pages, and the block still being filled takes at most one more. A single step then adds at most $c$ tokens, spread over no more than $\lceil c\rceil_{32}+1$ pages. The sum is $P_{\mathrm{S}}$.
\end{proof}

For $T = 4{,}096$, ratio 0.5 and $c = 512$, the bound gives $64 + 16 + 2 = 82$ pages, compared with 128. \sysS{} computes the keys of each step with attention restricted to the kept past. The corollary therefore compares it with hindsight on these keys, and \cref{sec:v1eval} measures the accuracy effect of the different keys.
\section{EvictOnce Design and Architecture}\label{sec:design}

\subsection{Page Presses Without Queries}\label{sec:press}
\textbf{Block score.} Within each KV head, the score of a 32 token block is the average L2 norm of the keys it holds. The keys are taken in the form the cache stores them: after rotary embedding and, in Qwen3, after key normalization. Rotation does not change a norm, and stored keys are never rewritten, so the score is stationary.

\textbf{Protected blocks.} The attention sink lives in the first block~\cite{xiao2024streamingllm}. Our presses never evict that block or the two most recent ones. Magnitude scores tend to push the sink out: without its protection, perplexity rose 7.7 times on GPT-2 and 50.5 times on Qwen2.5 0.5B in our small model runs.

\textbf{High tail, low tail or both.} Every press keeps the token count that the kvpress ratio prescribes, so all presses are compared at one kept share. The free capacity $k$ is split into $K_{\mathrm{hi}} = \lfloor h k \rceil$ blocks taken from the top of the score order and $K_{\mathrm{lo}} = k - K_{\mathrm{hi}}$ from the bottom (\cref{lem:pools}). The split $h=1$ is keep high, $h=0$ is keep low, and $h=0.5$ is two tail, and a calibrated press picks $h^\ast \in \{0, 0.25, 0.5, 0.75, 1\}$ per model from calibration data.

The two tail rule came from a retrieval test. Our first retrieval rule was keep high, and on Qwen2.5 0.5B it recovered 0 of 60 single passkeys. Keep low recovered 59 of 60, because the key it needed had a low norm. We then wrote down the two tail rule before running it, and it recovered 60/60 on two new prompt sets.

\textbf{A rule per model.} The useful tail differs between families. Llama does best with low norms and Qwen3 with a mixture. In a single long context setting, before any other setting ran, we fixed keep low for \llamaE{} and set $h=0.25$ for \qE{}. Both choices held across all other settings (\cref{sec:acc}).

\subsection{Units Beside the Cache}
\begin{figure}[t]
\centering
\fig{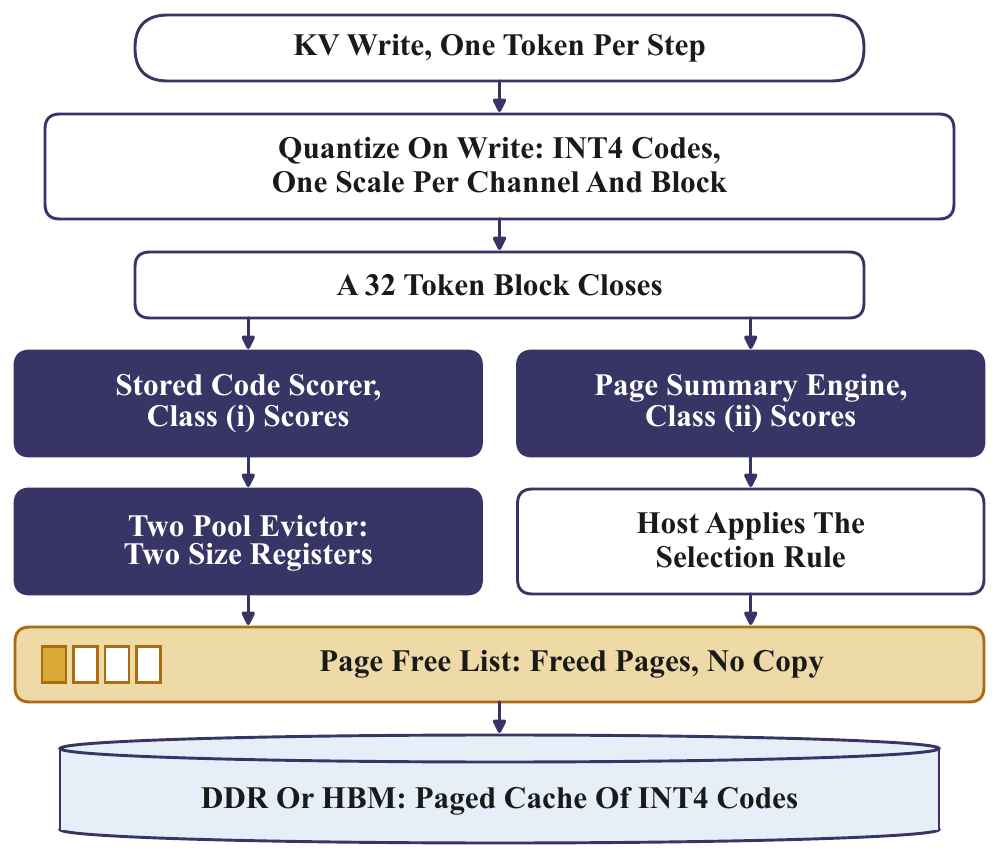}{0.85\columnwidth}{3.35in}{}
\caption{Units on the write path of the cache. A block is scored once, when it fills. The evictor compares the score against its two pools and frees at most one page for each arriving block. The summary engine writes one record per page and ranks the records on request.}
\label{fig:arch}
\end{figure}

\Cref{fig:arch} shows where the units sit: on the path by which keys enter the cache.

\textbf{Quantized storage.} The cache stores keys and values as 4 bit integers (INT4), and each channel of each block has its own scale, the key layout that KIVI also uses~\cite{liu2024kivi}.

\textbf{Scoring the stored codes.} The scorer reads codes and scales, not the original keys. Each code $c$ satisfies $|c| \le 8$, so $c^2 \le 4^3$, and the integer sum of squares over a block is at most $32 \cdot D \cdot 4^3$. That is $2^{17}$ at $D=64$ and $2^{18}$ at $D=128$, which fits an 18-bit and a 19-bit accumulator, so the integer part cannot overflow whatever the context length. Floating-point additions follow a fixed order, making the circuit's output identical to the C model's. On \llamaE{}, the order of blocks by code-based score and by float16 score agrees with an average rank correlation (Spearman) of 0.990.

\textbf{Two-pool evictor.} The evictor implements \cref{lem:pools}. Per KV head, it holds a pool for the high tail and a pool for the low tail, and an arriving block costs one comparison per pool (\cref{alg:decide}). The pool sizes are runtime registers, so every split, from keep high to keep low, uses the same circuit. The evictor sees only scores, never keys, and the RTL that HLS produces for it is the same at $D=64$ and $D=128$.

\begin{algorithm}[b]
\caption{The evictor's work when one block of a KV head fills. Our HLS evictor implements lines 3 to 8.}
\label{alg:decide}
\begin{algorithmic}[1]
\small
\REQUIRE high pool $P_{\mathrm{hi}}$ (size $K_{\mathrm{hi}}$), low pool $P_{\mathrm{lo}}$ (size $K_{\mathrm{lo}}$), protected set $F$
\STATE when $b$ is full, compute $s_b$ once from its keys
\STATE add $b$ to $F$ and take the oldest recent block $r$ out of $F$
\STATE insert $r$ into $P_{\mathrm{hi}}$, and on overflow remove the lowest entry, $o_{\mathrm{hi}}$
\STATE insert $r$ into $P_{\mathrm{lo}}$, and on overflow remove the highest entry, $o_{\mathrm{lo}}$
\IF{$o_{\mathrm{hi}} \notin P_{\mathrm{lo}}$} \STATE free the page of $o_{\mathrm{hi}}$ \ENDIF
\IF{$o_{\mathrm{lo}} \ne o_{\mathrm{hi}}$ and $o_{\mathrm{lo}} \notin P_{\mathrm{hi}}$} \STATE free the page of $o_{\mathrm{lo}}$ \ENDIF
\STATE a freed page is never read again (\cref{lem:pools})
\end{algorithmic}
\end{algorithm}

\begin{figure}[b]
\centering
\fig{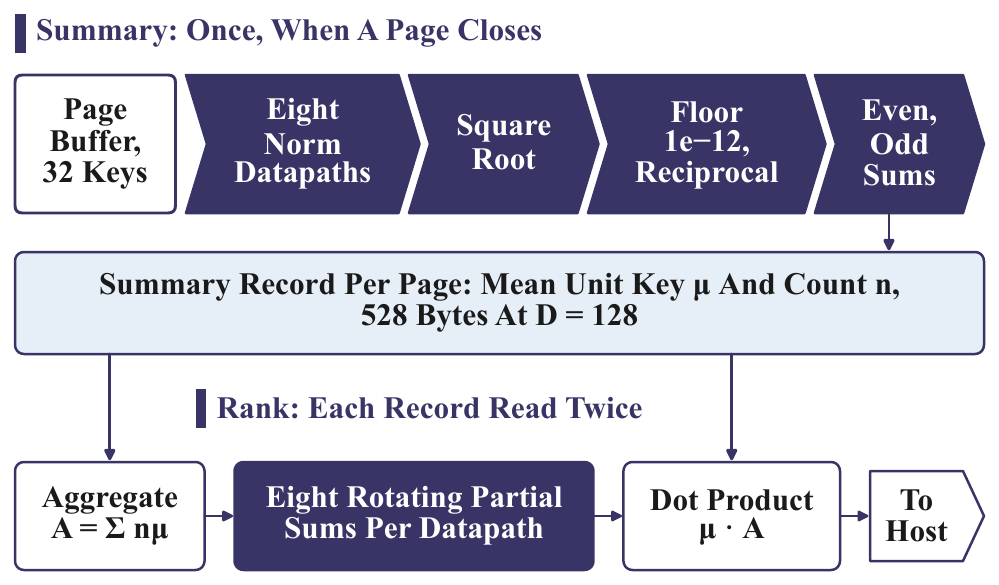}{0.85\columnwidth}{1.92in}{}
\caption{The page summary engine. \textsc{Summary} turns a full page into one record. \textsc{Rank} pools the records into $\mathbf{A}$ and returns the dot product of each record with it. A fixed order of float32 operations makes the board, the RTL, and the gate netlist agree with the C model on every bit of every finite output.}
\label{fig:pse}
\end{figure}

\textbf{Page summary engine.} This engine computes class (ii) scores (\cref{fig:pse}). It has two calls. \textsc{Summary} runs when a page fills. On eight parallel datapaths, it computes each key's sum of squares, takes the square root, clamps it at $10^{-12}$, and inverts it. Unit keys are summed per channel in two interleaved accumulators, which are then combined and divided by the token count to give the record $(\boldsymbol{\mu}_b, n_b)$. \textsc{Rank} first builds $\mathbf{A} = \sum_b n_b \boldsymbol{\mu}_b$ from the records and then returns $d_b = \boldsymbol{\mu}_b \cdot \mathbf{A}$ for every page, using eight rotating partial sums per datapath. A C model fixes each float32 operation and its order, so every finite output matches it exactly (\cref{sec:pseconst} covers NaN outputs). Each 528-byte record is read twice during a rank call, once for $\mathbf{A}$ and once for the product, so ranking moves 1{,}056 bytes per page at $D=128$, against 8{,}192 bytes of float16 keys (12.9\%). The host applies the press's keep rule to the returned products. The schedule of a call depends only on how many pages or records it carries and on the shape of the call before it, which \cref{sec:pseconst} measures cycle by cycle.

\subsection{EvictOnce Inside vLLM}\label{sec:vllm}
\begin{figure}[t]
\centering
\fig{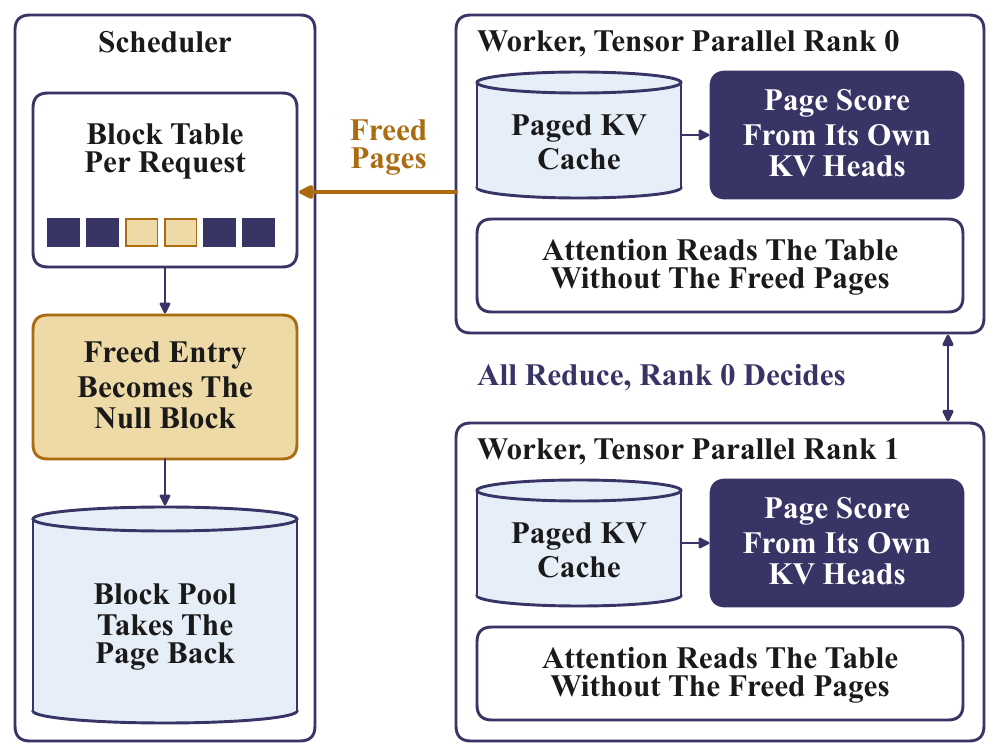}{0.85\columnwidth}{2.52in}{}
\caption{Where \sys{} acts inside vLLM. Each tensor parallel worker scores the completed pages of its own cache shard, the ranks combine their scores, and rank 0 decides. The scheduler writes the null block into the freed table entries and returns the pages to the pool, and attention then reads the table without them.}
\label{fig:vllmflow}
\end{figure}

We add \sys{} to vLLM as an extension that loads on server startup. We built it for two engines, V0 in release 0.10.0 and V1 in release 0.19.1. \Cref{fig:vllmflow} shows the parts involved, \cref{alg:vllm} gives the per request logic of decide mode, and \cref{lst:free} shows the release step as it ran in V0.

\textbf{Statistics.} Once a request's prefill is done, the extension reads the request's complete context pages straight from the paged key cache. Rotary embedding has already been applied there, and it does not change norms, so the mean norm per page, layer, and head is the block score of \cref{sec:press}. Under tensor parallelism, every rank sums $\log m_{\ell h}(b)$ over the KV heads it owns and over all layers. One all-reduce combines the ranks, and dividing by layers times all KV heads gives the average. This is \cref{eq:pu}.

\textbf{Selection.} Page 0 and the final two context pages are protected. The remaining capacity is filled from the two ends of the order of $s$, in the proportion $h$ of the press. Question tokens and generated tokens come after the context and are never evicted.

\begin{algorithm}[t]
\caption{Decide mode for one request in vLLM.}
\label{alg:vllm}
\begin{algorithmic}[1]
\small
\REQUIRE context pages $0,\dots,P-1$, keep ratio $r$, split $h$
\STATE each rank: $S_b \leftarrow \sum_{\ell}\sum_{h \in \text{rank}} \log m_{\ell h}(b)$ for $b < P-1$
\STATE all reduce: $s(b) \leftarrow S_b / (L \cdot H_{\mathrm{total}})$
\STATE protected $\leftarrow \{0, P-2, P-1\}$, capacity $k \leftarrow$ pages allowed by $r$ minus protected
\STATE keep the $\lfloor h k \rceil$ highest and the remaining lowest of the other pages
\STATE pending $\leftarrow$ context pages neither protected nor kept
\STATE at the next scheduler step: free pending pages (\cref{lst:free})
\end{algorithmic}
\end{algorithm}

\textbf{Freeing.} On the following scheduler step, the extension returns every page that was not selected to the block allocator and writes vLLM's null block into its table slot, the same marker vLLM uses for pages that slide out of a window. No data moves. The extension checks that each freed page has exactly one owner. A second version also handles pages shared through prefix caching (\cref{sec:v1eval}).

\begin{lstlisting}[language=Python, float=t, caption={Release step of \sys{} in vLLM V0, as run, with imports and counters left out. Each pending page returns to the allocator, and its table slot is set to the null block.}, label={lst:free}]
def _apply(scheduler):
    bm = scheduler.block_manager
    alloc = bm.block_allocator
    null = alloc.allocate_or_get_null_block()
    for seq_id, pages in EO.pending.items():
        bt = bm.block_tables.get(seq_id)
        if bt is None:        # finished before the step
            continue
        blocks = bt._blocks
        n_before = alloc.get_num_free_blocks(Device.GPU)
        n = 0
        for p in pages:
            assert p < len(blocks) - 1  # last page kept
            b = blocks[p]
            if b is null:
                continue
            alloc.free(b)
            blocks[p] = null
            n += 1
        assert alloc.get_num_free_blocks(Device.GPU) - n_before == n
    EO.pending = {}
\end{lstlisting}

\textbf{Decoding afterward.} New tokens keep their logical positions and slots, so rotary positions and cache writes are untouched. The attention kernel receives the block table without its null entries, with a sequence length 32 tokens shorter for each freed page. vLLM's sliding window code changes only these two fields, so the kernels need no changes.

\textbf{V1 and \sysS{}.} In V1 the scheduler and the workers are separate processes. After each step, every worker computes the page statistics of newly completed context pages from its own shard, and an all-reduce merges them. Rank 0 makes the selection, and a second all-reduce in which only rank 0 contributes broadcasts the pages to free. V1 prefills long prompts in chunks. Decide mode makes its one selection when the last chunk of the prompt is done. \sysS{} applies the online policy after every step that completes a context block, over the completed blocks only, and \cref{cor:stream} then limits the number of pages and determines the final set. The extension supports 32-token blocks, a single KV cache group for full-attention layers, and vLLM's Triton attention backend. Cascade attention and asynchronous scheduling must be off, and prefix caching is off except in \cref{sec:v1eval}.
\section{Experimental Setup}\label{sec:method}

\begin{figure*}[t]
\centering
\fig{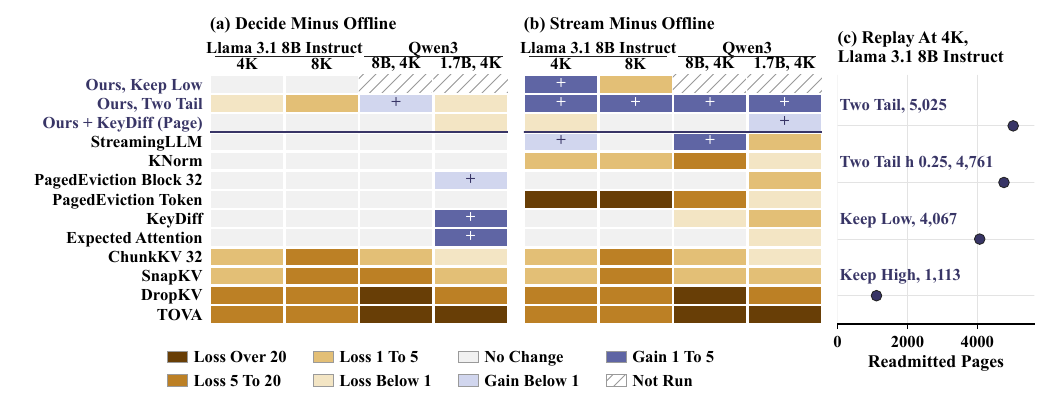}{0.85\textwidth}{2.95in}{}
\caption{The price of deciding online for good, relative to the offline press. (a) Decide run minus offline run: stationary presses change by 1.54 points or less, and query-dependent presses lose as much as 46.15. (b) Stream run minus offline run, where prefill also attends only to the kept past: query-dependent presses lose as much as 45.38. Keep low was not run on Qwen3. (c) Pages that a later step wants back when kvpress code runs on longer and longer \llamaE{} prefixes, over 20 rows, across all layers and heads. A plus sign marks a run above offline.}
\label{fig:perm}
\end{figure*}

\textbf{Models and data.} Long context accuracy is measured on \llamaE{}~\cite{llama3} and \qE{}~\cite{qwen3}, and on \qS{} as a smaller relative. GPT-2 (124M)~\cite{radford2019gpt2} and Qwen2.5 0.5B~\cite{qwen25} served for the early design decisions of \cref{sec:design}. RULER~\cite{hsieh2024ruler} contributes a tenth of its rows at 4K tokens and a twentieth at 8K and 16K, and the 16 English tasks of LongBench~\cite{bai2024longbench}, truncated for all presses to the first 16{,}384 tokens. Compression ratios are 0.5 and 0.75. We report a RULER setting only when the uncompressed model reaches at least 80 on it. Data for the privacy study are listed in \cref{sec:security}.

\textbf{Presses and number formats.} Every long context press runs in kvpress~\cite{kvpress} at a single fixed commit. Baselines are the 12 earlier presses of \cref{tab:taxonomy} and a random press. For long contexts, the kvpress code for Expected Attention exceeds the float16 range, so we also run a version with float32 statistics and keep whichever is better per setting. Turing GPUs (RTX 2080 Ti) have no bfloat16, so long contexts run in float16. To bound this choice, we ran 2\% of the RULER 4K rows in float32 as well. For every pair of presses, we measured how much their accuracy difference changed between the two formats. The 95\% bootstrap bound on this change was at most 3.00 points on \llamaE{} and 4.45 on \qE{}, and we treat differences inside these bands as unresolved. The same test with bfloat16 emulated on the server CPU, against float32, gave 7.08 points on \llamaE{}. Two tail moved the most there, falling by 2.69 points (95\% interval 0.58 to 5.19). We also ran every RULER 4K row of both 8B models on one RTX PRO 5000 Blackwell GPU, without compression and with 14 presses, five of ours and nine published, once in bfloat16 and once in float16. Bfloat16 moved accuracy by at most 0.87 points on \llamaE{} and 1.04 on \qE{}, below both float16 bands. Float16 on this card scored 95.89 and 95.16 without compression, against 95.89 and 95.18 on the RTX 2080 Ti, gave the same answer text on 99.2\% and 99.5\% of those rows, and moved no press by more than 0.37 and 0.51 points. No paired difference between formats or between cards was significant after Holm correction.

\textbf{The \sacc{} protocol.} Each press is run three times at one kept share on one set of rows. \emph{Offline} applies kvpress's hook once to the whole context and thus sees everything. \emph{Decide} lets the press choose at each 512-token chunk boundary and keeps every choice, while the stored keys and values still come from attention over the full past. \emph{Stream} also decides at chunk boundaries but computes each chunk using attention only over the kept past, as a serving engine would. The gap from offline to decide isolates the cost of online choice, and the gap from decide to stream isolates the cost of computing over a compressed past. We wrote four checks down before running. P-S1: our presses in decide keep the offline set exactly for lengths divisible by 32, and lose under 32 tokens per head for other lengths. P-S2: for our presses, offline and decide accuracy differ by at most one point. H-S3: every press that is not stationary scores lower in stream than offline. H-S4: in stream mode, the rule press of each model is compared one to one with the 10 published presses in \sacc{} and with our remaining block presses, and Holm correction covers the whole set of comparisons.

\textbf{Replay.} The replay applies each press's own compression code to prefixes of growing length at a fixed capacity and logs each page that some longer prefix would select again. Such a page could not have been freed.

\textbf{Our serving engine.} Its KV pool has a fixed size, 1.5~GiB for \llamaE{} and 3~GiB for \qS{}, made of 32 token pages. Every layer and KV head has its own page table. The engine batches continuously and decodes 512 tokens per question. kvpress's scorer grades the answers. On the CPU, the engine's outputs match those of Hugging Face with kvpress token for token. Token presses run in two ways, leaving survivors in place and copying them into new pages.

\textbf{vLLM runs.} In both vLLM releases we use float16 and blocks of 32 tokens, run without CUDA graphs except where \cref{sec:vllmeval} says so, and disable prefix caching except in the test of \cref{sec:v1eval}. \qS{} uses one GPU and the 8B models two, with tensor parallelism. The extension has 368 lines of Python code and leaves vLLM's kernels and memory layout as is. Every engine receives the token IDs of the \sacc{} rows. Four acceptance tests and their thresholds were set in advance. \emph{Identity}: the extension scores pages but frees none (ratio $10^{-9}$), and the generated tokens must equal stock vLLM's. \emph{Agreement}: with eviction active, the freed set matches the offline \sacc{} decision for the same press on 99\% or more of eligible pages, and answers are graded according to the \sacc{} rule. Only the selection function is shared between vLLM and \sacc{}. \emph{Capacity}: for 64 requests sharing a fixed KV pool, the number running together and the number preempted, with and without \sys{}. \emph{Step time}: time per decode step at equal batch size.

\textbf{Timing rules and statistics.} Every 200~ms we logged GPU clocks, temperature and throttle reasons, and every 5~s the owners of GPU processes. A run counts only when no foreign process appears, and throttling occurs in fewer than 5\% of samples. A configuration is valid if two repeats of both arms are within 20\% of each other. These rules, and the hypothesis, test, and decision rule of every experiment family, were written down before the runs. All tests are paired on identical rows. For long contexts, we use sign tests and apply Holm correction separately for each combination of model, benchmark, length, and ratio.

\textbf{Hardware flow.} We wrote the three units in C++, synthesized them with Vitis HLS 2024.2, and implemented them at 250 and 300~MHz for two targets, the Alveo U55C part and the K26 module on a Kria KV260. Board power comes from its INA260 monitor in three alternating pairs of 60~s idle and work windows. We take dynamic power as the work window mean less the average of its neighboring idle windows, and multiply it by the measured time per item to get energy per item. For the CPU baseline, the same C source runs on a single core and on four Cortex-A53 cores, while the FPGA fabric is unprogrammed. Our ASIC numbers use Yosys~\cite{yosys} and OpenROAD~\cite{openroad} with the Nangate45 library~\cite{nangate45}. \Cref{tab:hw} gives them after placement, and \cref{sec:hw} adds clock tree synthesis, detailed routing, and parasitic extraction for the summary engine.
\section{Evaluation}\label{sec:eval}

\subsection{Are Online Decisions Final?}\label{sec:perm}
\textbf{Replaying kvpress.} No stationary press asks for a page back on \qS{} or \qE{}. On \llamaE{}, our four block presses ask for pages back only at the very last step, when the final page is partly filled, which is the situation of \cref{cor:boundary} (\cref{fig:perm}(c)). The largest return is 13 tokens per KV head, below the bound of 31.

\textbf{The checks fixed in advance.} P-S1 passes for every block press of ours in every setting of \cref{fig:perm} where it ran: decide stays within 31 tokens per head of the offline set. P-S2 passes everywhere except one case. On \llamaE{} at 8K, two tail moves by 1.54 points, which is one question out of 65, while the bound set beforehand was one point. Keep low, the press chosen for that model, does not move at all on the same rows.

\label{sec:cost}\textbf{What online choice costs.} The presses steered by the latest queries pay most. TOVA loses up to 46.15 points (\qE{}, 4K, 100.00 offline and 53.85 in decide, \cref{fig:perm}(a)). The last column of \cref{tab:taxonomy} gives the cost of every press on \qS{}.

\textbf{What a compressed past costs.} In stream mode (\cref{fig:perm}(b)), TOVA and DropKV drop furthest, and on \qS{} both drops are significant ($p = 7\times10^{-22}$ and $2\times10^{-9}$). As H-S3 predicts, both fall in all four settings, and six of these eight drops survive Holm correction (not DropKV at 4K and TOVA at 8K, both on \llamaE{}). After the correction, no other press that is not stationary is separated from offline, so H-S3 is supported only for these two. Our 32-token norm presses and \pkd{} score at most 1.54 points below decide at 4K and 8K. Token-level PagedEviction and KNorm fall further, although both are stationary and nothing is ever readmitted. Their loss comes from prefilling over a past made of isolated tokens.

\textbf{Our press against the others in stream mode.} After Holm correction, the rule press of \llamaE{} (keep low) is ahead of 7 of the 10 published presses at 4K and of 5 at 8K, and behind none. On \qE{}, $h{=}0.25$ beats 7, and Expected Attention and block PagedEviction beat it. On \qS{}, two tail beats 3, and ChunkKV, KeyDiff, and Expected Attention beat it, as does our own \pkd{}. The other pairs are not separated by the test.

\subsection{Accuracy per Token and per Byte}\label{sec:acc}
\textbf{The fixed tail rules.} The rules chosen per model in \cref{sec:design} were not overturned on any other setting. On \llamaE{}, RULER 4K, ratio 0.75, keep low wins against the calibrated split on 125 rows and loses on 37 ($p = 2.3\times10^{-12}$). Over 375 LongBench rows, two tail on \qE{} and the calibrated split on \llamaE{} are 0.83 and 0.80 points from the uncompressed models.

\textbf{When tokens are matched.} The best query dependent presses are more accurate than ours at equal tokens. On \llamaE{} at RULER 16K, AdaKV with DropKV reaches 87.12, Expected Attention with float32 statistics 86.97, \pkd{} 81.23, and our best norm press 76.92. At 4K, \pkd{} is ahead of our best norm press by 5.3 points on \llamaE{} and by 4.9 points on \qE{}, and at 8K, the test does not separate them. A class (ii) score is the more accurate way to evict pages, and this is the score the summary engine serves.

\begin{figure}[t]
\centering
\fig{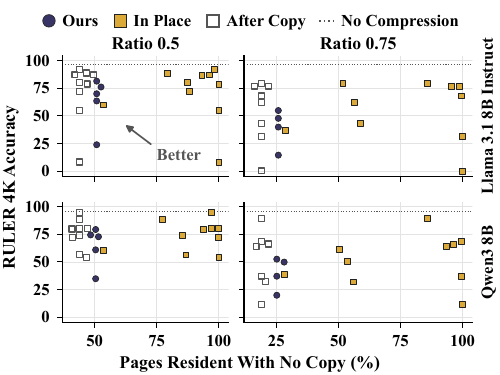}{0.8\columnwidth}{3.1in}{}
\caption{Accuracy against memory. RULER 4K accuracy over 650 rows on the vertical axis, fraction of dense 32-token pages still allocated without copying (40 rows) on the horizontal axis. Token presses after copying into 50\% and 25\% of the pages are drawn 6 points to the left, and markers that would overlap are shifted sideways by at most 6.9 points.}
\label{fig:frontier}
\end{figure}

\textbf{When memory is matched.} Ordering by pages instead of tokens changes the picture (\cref{fig:frontier}). At a ratio of 0.5, SnapKV, AdaKV, Expected Attention, and TOVA keep 77\% to 100\% of their pages allocated, so their extra accuracy does not save any memory. If emptiness is counted per head, only our presses, block PagedEviction, ChunkKV, and StreamingLLM free close to half of the pages in place. Counted in a shared table, block PagedEviction frees nothing and ChunkKV at most 10.5\% (\cref{tab:shared}).

\begin{figure}[t]
\centering
\fig{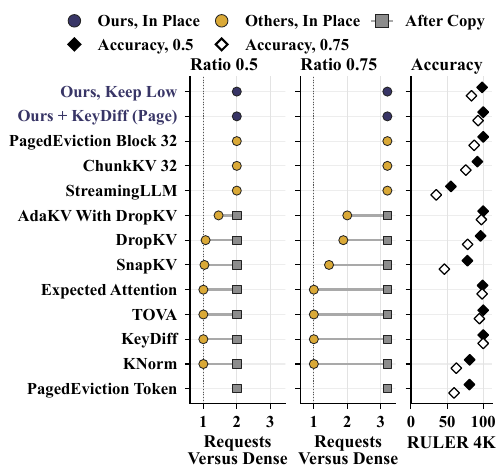}{0.85\columnwidth}{3.15in}{}
\caption{Our serving engine with pages per head, \llamaE{}, 1.5~GiB pool. Left and middle: requests running together relative to the uncompressed model at ratios 0.5 and 0.75, with survivors left in place (circles) or copied into new pages (squares). Right: RULER 4K accuracy of the same runs, graded by kvpress's scorer.}
\label{fig:serving}
\end{figure}

\textbf{Serving with pages per head.}\label{sec:serving} Our engine maintains a page table for each layer and KV head, which allows per-head page presses to free memory (\cref{fig:serving}). On \llamaE{} with a 1.5~GiB pool at ratio 0.5, the 32 token page presses run twice as many requests at once as the uncompressed model (2.00 times) and copy nothing. \pkd{} answers every question correctly at 2.02 times the uncompressed tokens per second. Token presses that leave survivors where they are manage 1.00 to 1.10 times, and AdaKV 1.45 times. They reach two times only by copying survivors into new pages, which moves 15{,}229~MiB. At ratio 0.75, keep low runs 3.20 times as many requests and moves nothing.

\textbf{Gated attention, learned sinks, softcapping and a hybrid.} We ran RULER 4K at ratio 0.5 on six more models: Gemma~2 2B~\cite{gemma2}, which caps attention logits, gpt-oss-20b~\cite{gptoss}, which adds a learned sink to each head, the hybrid Falcon-H1-1.5B-Instruct~\cite{falconh1}, and three 1B models from a gated attention study, with no gate, a gate per head, and a gate per element after attention~\cite{gatedattn}. Each has 650 rows, except gpt-oss-20b, which runs on CPU in float32 with its MXFP4 experts dequantized, on 130 rows. AdaKV, Expected Attention and KVzip~\cite{kvzip} hide keys by masking, which kvpress supports only with attention backends other than plain PyTorch attention. Gemma~2 and gpt-oss-20b need plain PyTorch attention for the softcap and the sinks, so these three presses do not run on them. On Falcon-H1, every press acts only on the attention cache, leaving the state-space path intact. Without compression, the five models other than gpt-oss-20b score 71.60, 80.97, 86.48, 84.90 and 85.78. On each, the best of our four splits, chosen on these rows, scores above KNorm on paired rows (sign test, $p < 0.001$): 61.84 against 55.78 on Gemma~2, 53.78 against 27.15 on Falcon-H1, and 56.74, 60.82, and 52.56 against 10.13, 6.41 and 5.82 on the three gated models. KNorm's low scores agree with ValueDiff~\cite{valuediff}. The best split depends on the gate: two tail without a gate, keep high with either gate (60.82 and 52.56, against 56.34 and 43.31 for two tail). Our norm presses are not the most accurate here. KeyDiff leads on Gemma~2 and Falcon-H1 (65.94 and 69.60), and KVzip on the gated models (84.36, 79.83 and 84.26). \pkd{} scores 61.82 to 67.81 on these five models. Block PagedEviction is below our best split with the head gate ($p = 0.023$), level with it on the other two models of that study ($p = 0.85$ and $0.73$), and above it on Gemma~2 and Falcon-H1 ($p = 0.002$ and $p < 0.001$). gpt-oss-20b often writes numbers with separators or bold marks, which RULER's string match counts as misses. Removing them from the answer and the reference raises its uncompressed score from 72.22 to 91.62, and we report both. The same removal changes Falcon-H1 by 3.62 points without compression and the gated models by at most 0.12. On gpt-oss-20b, over its 130 rows, our best split ($h = 0.25$) scores 40.44 against 29.12 for KNorm (31 rows better and 11 worse, $p = 0.003$), and 47.16 against 32.34 after the removal. Block PagedEviction (50.31) and StreamingLLM (50.76) are above it ($p = 0.025$ and $0.015$), and ChunkKV with 32 token chunks leads (63.60).

\subsection{Page Uniform Presses}\label{sec:pueval}
One decision per page costs some accuracy on one model and none on the others (\cref{tab:pu}). We ran the presses of \cref{sec:pu} through \sacc{} on the rows of the per-head study, using RULER 4K at a ratio of 0.5. In every row and mode, all layers and KV heads held the same pages, and no page came back. Offline and decide were identical across all norm-based PU presses on the two 8B models, as required by \cref{cor:pu}.

\begin{table}[b]
\centering
\caption{Accuracy (\%) with one decision per page and with decisions per head. PU entries give offline and stream. Decide reproduces offline everywhere except PU two tail on \qS{} (66.38) and \pukd{} on \qS{} (79.38) and \qE{} (94.62). RULER 4K, ratio 0.5, 260 questions for \qS{} and 130 for each 8B model.}
\label{tab:pu}
\footnotesize
\setlength{\tabcolsep}{2pt}
\begin{tabular*}{\columnwidth}{@{\extracolsep{\fill}}lcC{2.4cm}c@{}}
\toprule
 & \qS{} & \llamaE{} & \qE{} \\
\midrule
Uncompressed & 98.69 & 100.00 & 100.00 \\
\midrule
\multicolumn{4}{@{}l}{\textit{One decision per page (offline / stream)}} \\
\pukd{} & 80.00 / 80.92 & 100.00 / 100.00 & 91.54 / 95.38 \\
PU keep low & 74.31 / 71.46 & 99.23 / 99.23 & 94.92 / 95.69 \\
PU $h{=}0.25$ & 67.23 / 67.23 & 98.46 / 99.23 & 86.31 / 88.00 \\
PU two tail & 66.00 / 64.85 & 95.69 / 98.77 & 71.38 / 76.31 \\
\midrule
\multicolumn{4}{@{}l}{\textit{Decisions per head (offline)}} \\
\pkd{} & 77.69 & 100.00 & 94.62 \\
Keep low & n/a & 97.69 & n/a \\
$h{=}0.25$ & n/a & n/a & 90.62 \\
Two tail & 54.15 & 79.54 & 89.23 \\
\bottomrule
\end{tabular*}
\end{table}

Applying one rule both ways, the page uniform form matches or beats the per-head form on \qS{} and \llamaE{} and trails it on \qE{}. \pukd{} leads on \qS{} and \llamaE{}. It is not stationary. In vLLM, it is selected once after prefill from the entire context, yielding the offline set (\cref{sec:vllmeval}). On each model, the top page uniform press scores no lower than the top per-head block press. Both tops are chosen per model on these rows, so this compares upper envelopes rather than held-out results. In a shared table, half of the pages are freed only by the page uniform presses.

\subsection{vLLM V0}\label{sec:vllmeval}
\textbf{Identity and agreement.} In vLLM~0.10.0 (\cref{tab:vllm}), each of the three models produced 20 of 20 requests that were token identical to stock vLLM, at one and at two GPUs. Across all nine model-and-press combinations, the pages freed by vLLM matched the offline \sacc{} decision for 99.64\% to 99.93\% of eligible pages. Accuracy in vLLM was 0.00 to 0.46 points above \sacc{}, and no request was preempted.

\begin{table}[b]
\centering
\caption{\sys{} in vLLM 0.10.0 (V0). \Cref{sec:v1eval} reports vLLM 0.19.1 (V1). Agreement: percentage of eligible pages on which vLLM and the offline \sacc{} set agree, for PU two tail, PU $h{=}0.25$ and PU keep low, then accuracy in vLLM and in \sacc{}. Capacity: mean requests running together, stock vLLM then \sys{}, for pools of 512 and 1024 blocks (\qS{}) or 256 and 384 (8B). Ratios to stock vLLM are in \cref{fig:vllmratio}. Fused kernel: Triton statistics, PU keep low. No run preempted a request.}
\label{tab:vllm}
\footnotesize
\setlength{\tabcolsep}{3pt}
\begin{tabular*}{\columnwidth}{@{\extracolsep{\fill}}L{3.0cm}ccc@{}}
\toprule
 & \qS{} & \begin{tabular}[b]{@{}c@{}}Llama 3.1\\8B Instruct\end{tabular} & \qE{} \\
\midrule
GPUs (tensor parallel) & 1 & 2 & 2 \\
Identity (requests) & 20 / 20 & 20 / 20 & 20 / 20 \\
Agreement (\%) & 99.7, 99.7, 99.9 & 99.8, 99.9, 99.9 & 99.8, 99.6, 99.8 \\
\quad PU two tail & 66.46 / 66.00 & 95.85 / 95.69 & 71.69 / 71.38 \\
\quad PU $h{=}0.25$ & 67.38 / 67.23 & 98.46 / 98.46 & 86.46 / 86.31 \\
\quad PU keep low & 74.77 / 74.31 & 99.23 / 99.23 & 94.92 / 94.92 \\
Pages freed, agreement runs & 15{,}496 & 7{,}615 & 7{,}615 \\
Capacity, smaller pool & 3.95 / 6.30 & 1.98 / 2.87 & 1.98 / 2.87 \\
Capacity, larger pool & 7.85 / 12.49 & 2.87 / 4.81 & 2.87 / 4.81 \\
Fused kernel, identity & 20 / 20 & 20 / 20 & 20 / 20 \\
Fused kernel, agreement (\%) & 100.0 & 100.0 & 100.0 \\
\bottomrule
\end{tabular*}
\end{table}

\begin{figure}[t]
\centering
\fig{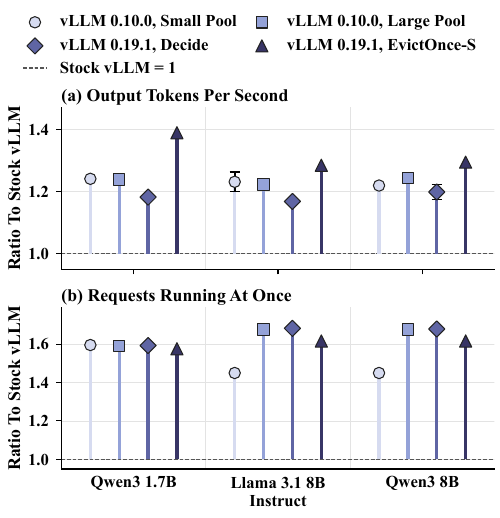}{0.85\columnwidth}{3.45in}{}
\caption{\sys{} relative to stock vLLM in a fixed KV pool, 64 requests near 4K tokens: vLLM 0.10.0 at two pool sizes, and vLLM 0.19.1 in decide mode and with \sysS{} (prefill steps of 512 tokens). (a) Output tokens per second. (b) Requests running together. Markers are the mean of two repeats, and whiskers span the repeats where they are visible.}
\label{fig:vllmratio}
\end{figure}

\textbf{Capacity.} With 64 requests of about 4K tokens and 128 output tokens each in a fixed pool, \sys{} kept 1.59 times as many requests running on \qS{} at either pool size, and 1.45 and 1.68 times as many on the 8B models at 256 and 384 blocks. Three things keep the gain under two: V0 must allocate the full prompt before \sys{} can release half of it, question-and-answer pages are never evicted, and a pool can hold only a whole number of requests. In every run, \sys{} ran more requests together and produced more output tokens per second than stock vLLM (\cref{fig:vllmratio}).

\begin{figure}[t]
\centering
\fig{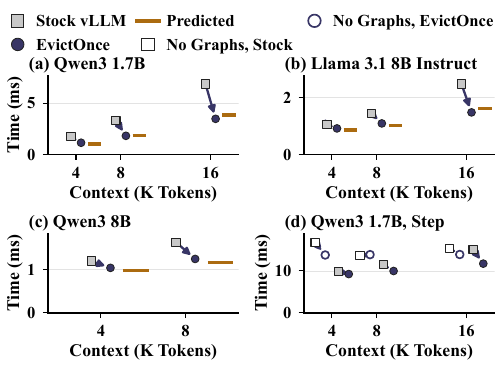}{0.8\columnwidth}{3.25in}{}
\caption{Decode time against context length in vLLM 0.10.0. (a) to (c) Time in the attention kernel on rank 0, batch 2 for \qS{} and batch 1 for the 8B models, with the prediction of \cref{eq:bw} subtracted from stock vLLM. \qE{} was not run at 16K. (d) Median decode step of \qS{} at batch 2, runs without CUDA graphs as hollow markers, runs with them as filled markers.}
\label{fig:kernel}
\end{figure}

\textbf{Throughput and step time.} All 60 timed V0 runs met the telemetry rule. In the capacity runs, \sys{} produced 1.22 to 1.24 times as many output tokens per second as stock vLLM and finished in 18\% to 20\% less time, although prefill with scoring took 0.5\% to 3.0\% longer. At equal batch size, the decode step was 0.7\% to 3.2\% shorter on \llamaE{} (batch 1 to 3) and 2.4\% to 2.5\% longer on \qE{} (batch 2 and 3). We leave out \qE{} at batch 1, where two stock runs differed by 19\%, and \qS{}, where no batch size met the repeat rule.

\textbf{A model of the saving.} A decode step reads the keys and values of every resident token. With $L$ layers, $H$ KV heads, head size $D$, $e$ bytes per element and tensor parallelism $P$, each token costs $\beta = 2 L (H/P) D e$ bytes per GPU. Freeing $n_f$ context tokens in each of $B$ requests removes $B\, n_f\, \beta$ bytes from every step, so a kernel that streams the cache at peak bandwidth $W$ saves
\begin{equation}
\Delta t_{\mathrm{attn}} \approx (B\, n_f\, \beta)/W \label{eq:bw}
\end{equation}
per step. In the capacity runs \sys{} freed 3{,}768 pages over 64 requests, so $n_f = 1{,}884$ tokens, and the RTX 2080 Ti has $W = 616$~GB/s~\cite{nvidiaturing}. At $P=2$, $\beta$ is 64~KiB for \llamaE{} and 72~KiB for \qE{}. For $B = 3$, \cref{eq:bw} predicts $3 \cdot 1{,}884 \cdot 65{,}536 / 616\times10^{9} = 0.601$~ms and $3 \cdot 1{,}884 \cdot 73{,}728 / 616\times10^{9} = 0.676$~ms. Profiling 50 decode steps on rank 0 at batch 3, the paged attention kernel took 1.725~ms per step in stock vLLM and 1.200~ms with \sys{} on \llamaE{}, a saving of 0.525~ms or 0.87 of the prediction, and 2.012 against 1.366~ms on \qE{}, a saving of 0.646~ms or 0.95 of the prediction. Almost all attention time spent on the freed pages thus disappears. At these batch sizes, a V0 step without CUDA graphs is limited by host work, so at 4K tokens, the benefit appears as more concurrent requests rather than shorter steps.

\textbf{Longer contexts and CUDA graphs.} \Cref{eq:bw} grows with the freed tokens, so the saving should grow with context. We recorded the prediction before measuring \qS{} at 4K, 8K, and 16K tokens at batch 2 (\cref{fig:kernel}). Measured savings were 0.83, 1.04, and 1.13 of the predicted values, and the 8B models at batch 1 follow the same trend. By default, vLLM records decoding in CUDA graphs, which removes most of the host work. For \qS{} at batch 2 (\cref{fig:kernel}(d)), the median step went from 9.86 to 9.26~ms at 4K, from 11.50 to 9.99~ms at 8K, and from 15.07 to 11.74~ms at 16K, which is 22\% shorter. The step savings of 0.60, 1.51, and 3.33~ms agree within 0.1~ms of the kernel savings profiled in separate runs: 0.59, 1.52, and 3.41~ms. On \llamaE{} with two GPUs, tensor parallelism and CUDA graphs at batch 1, the median step went from 21.84 to 21.69~ms at 4K and from 22.01 to 21.74~ms at 8K. These savings of 0.15 and 0.27~ms agree within 0.1~ms with the kernel savings of 0.14 and 0.34~ms. At batch 1, an 8B step is bound by reading the weights, so the saving is about 1\% of the step. With CUDA graphs, the 16K run did not fit on two 11~GB cards.

\textbf{A fused kernel and \pukd{}.} A Triton kernel computes the statistics of \cref{eq:pu} directly from vLLM's paged cache with one launch per layer, for both the V0 and the V1 layout. It passed both acceptance tests (\cref{tab:vllm}). \sys{} also runs \pukd{} in vLLM 0.10.0, reading each page's keys once, and its freed sets match the offline \sacc{} sets on 99.80\%, 99.85\%, and 99.80\% of eligible pages for \qS{}, \llamaE{}, and \qE{}, respectively.

\subsection{vLLM V1 and Eviction During Prefill}\label{sec:v1eval}
\begin{figure}[b]
\centering
\fig{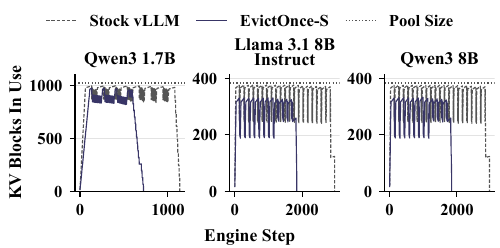}{0.8\columnwidth}{2.0in}{}
\caption{KV blocks in use at each engine step of vLLM 0.19.1, prefill in chunks of 512 tokens, 64 requests near 4K tokens, pools of 1{,}024 blocks (\qS{}) and 384 (8B models), no preemption. Because more requests fit, \sysS{} finishes in fewer steps. The two 8B models have the same pool and almost the same prompts, so their curves nearly overlap.}
\label{fig:prefill}
\end{figure}

\textbf{Correctness.} In vLLM 0.19.1, identity held for 20 of 20 requests on all three models. Decide mode passed agreement with 99.70\%, 99.92\% and 99.67\% of eligible pages matching the offline set. With 512 tokens per step, \sysS{} never exceeded the bound of \cref{eq:prefillpeak} in any request, while stock V1 holds all context pages until the prompt is complete (\cref{fig:prefill}). Its accuracy was 65.23 (PU two tail, \qS{}), 99.23 (PU keep low, \llamaE{}) and 86.92 (PU $h{=}0.25$, \qE{}), in each case between the offline and stream values of \sacc{} (\cref{tab:pu}).

We first checked the final pages of \sysS{} against the offline \sacc{} set. That set comes from keys of a full prefill, which \cref{cor:stream} does not cover, and the sets differed. The check that the corollary does cover rebuilds the hindsight set from the page scores that \sysS{} itself logged, each recorded once when its page filled. Every request passed within the bound of \cref{cor:boundary}: 260 of 260, 130 of 130, and 130 of 130.

\textbf{Fixed pool.} At the larger pools with 64 requests, decide mode ran 1.59 to 1.68 times as many requests together as stock V1, and \sysS{} 1.58 to 1.62 times as many as stock V1 with the same 512 token steps, by the scheduler's own counts and with no preemption. Output tokens per second rose by 1.17 to 1.20 times in decide mode and 1.28 to 1.39 times with \sysS{} (\cref{fig:vllmratio}). A first set of these 24 runs landed on GPUs that throttled (median clock 300~MHz, throttling in 85\% to 100\% of samples) and failed the telemetry rule. We reran them unchanged on GPUs that did not throttle, and all 24 were valid.

\textbf{Prefix caching.} With prefix caching, several requests hold the same pages, and vLLM frees a page only when no request holds it. A second version of the extension drops a shared page from the table of the request that evicts it, leaving its release to vLLM's reference count. It also scores the pages a request finds in the cache, which it did not compute itself. We ran every RULER 4K row of the acceptance tests twice, so that two requests hold each context, with prefix caching enabled and disabled. In all eight runs, no requests were preempted, and the pool ended with the same number of free pages it began with. In decide mode, the freed pages matched the offline set in 99.68\% and 99.92\% of decisions with prefix caching on (\qS{} and \llamaE{}), compared to 99.70\% and 99.93\% with it off, and accuracy was identical at 66.54 and 99.23. Of the pages one copy dropped, 57\% were still held by the other copy and stayed in memory until both had dropped them, as expected for a shared prefix~\cite{ampavatina2026agents}. In \sysS{}, a request that finds its prompt in the cache decides once, at the end of prefill, and accuracy stayed within 2.85 points of the acceptance runs.

\subsection{Hardware}\label{sec:hw}
All scorer outputs and all evictor rows equaled the C model for keys from nine models. The 300~MHz build passed 47 of 47 checks and the summary engine 76 of 76.

\textbf{Time and energy.} Measured on the board at 299.997~MHz (\cref{tab:hw}) against the same C code on one and on four Cortex-A53 cores, the scorer at $D=128$ needs 42.63~\textmu s and 1.676~\textmu J per block end to end. The A53 spends 3.747~\textmu J per block on one core and 3.797~\textmu J on four, so more cores save time but not energy. Four throughput scorers at 250~MHz finish a block every 2.06~\textmu s, 2.07 times faster than all four A53 cores together. Since each decoded token of \llamaE{} fills 8 blocks on average, scoring costs 16.5~\textmu s per token. A GPU is faster still: an RTX 2080 Ti scores a block in 22.0~ns at $D=128$, for about 5~\textmu J of board energy above idle, roughly three times the FPGA's energy. The units are meant for pages that sit outside GPU memory, in host or pooled memory, where ranking needs a 1{,}056-byte summary rather than 8~KiB of float16 keys.

\begin{table}[t]
\centering
\caption{Cost of the units. Upper part: U55C after implementation, HLS cycles per block for scorers and per arriving block for the evictor. Lower part: Nangate45 after placement, vectorless power, area with FakeRAM45 memories, energy per summary and per ranked record. Board timing is in the text. $^{\ast}$HLS estimate for the K26.}
\label{tab:hw}
\footnotesize
\setlength{\tabcolsep}{2.5pt}
\begin{tabular*}{\columnwidth}{@{\extracolsep{\fill}}lrrrr@{}}
\toprule
\textbf{FPGA, U55C at 300~MHz} & LUT & FF & DSP & Cycles \\
\midrule
Evictor & 813 & 872 & 0 & 6 to 29 \\
Scorer, $D{=}128$ & 546 & 869 & 7 & 6{,}914 \\
Throughput scorer, $D{=}128$ & 5{,}039 & 14{,}899 & 31 & 1{,}892 \\
Summary engine$^{\ast}$, $D{=}128$ & 17{,}543 & 31{,}875 & 114 & n/a \\
\midrule
\multirow{2}{*}{\textbf{ASIC, Nangate45}} & Clock & Area & Power & Energy \\
 & (ns) & (mm$^2$) & (mW) & (\textmu J) \\
\midrule
Evictor, logic only & 2.5 & 0.0083 & 3.0 & n/a \\
Scorer, integer datapath & 1.25 & 0.0043 & 2.8 & n/a \\
Summary engine, $D{=}64$ & 6.0 & 0.272 & 45.7 & 0.146 / 0.009 \\
Summary engine, $D{=}128$ & 6.0 & 0.345 & 53.7 & 0.341 / 0.021 \\
\bottomrule
\end{tabular*}
\end{table}

\textbf{Evictor.} Inside the kernel, one arrival takes 31.8 cycles (106~ns), and pages are freed in a bounded number of cycles without any CPU. Counting the call from the host, an arrival takes 385~ns, longer than on one A53 core, and 0.033~\textmu J against 0.013~\textmu J on the core.

\textbf{Summary engine.} Compared with all four A53 cores, one engine builds a page summary 5.4 times faster with 9.2 times less dynamic energy at $D=128$ (4.1 and 8.7 times at $D=64$), and ranks 1.05 times faster with 2.2 times less energy (1.10 and 2.0 times at $D=64$). Inside the engine, ranking a record takes 379~ns, and the host call adds 234~ns per record. The complete design of one engine occupies 16.5\% of the K26's LUTs, 16.7\% of its block RAM and 9.1\% of its DSPs.

From the host call to the result at $D = 128$, the summary engine takes 6.69~\textmu s and 3.129~\textmu J per page, against 144.58~\textmu s and 28.73~\textmu J on one core and 36.40~\textmu s and 28.70~\textmu J on four. Ranking a page takes 0.613~\textmu s and 0.268~\textmu J, against 2.526~\textmu s and 0.582~\textmu J on one core and 0.641~\textmu s and 0.582~\textmu J on four. One core scores a block in 16.83~\textmu s and four cores in 4.27~\textmu s, faster than the board's 42.63~\textmu s, yet the board spends less than half of their energy per block. The cores evict one arrival in 77~ns and 19~ns, for 0.013 and 0.014~\textmu J, respectively.

\textbf{Toward silicon.} We ported the summary engine to portable RTL built on Berkeley HardFloat units~\cite{hardfloat}, preserving each float32 operation of the C model and its order. Its outputs equaled those of all four FPGA test vector sets. The gate netlist and the placed netlist with timing reproduced every output for two more sets of 60 pages each, including pages of zeros, pages of subnormals and partly filled pages. After global placement with OpenROAD's buffering and sizing, both widths close at 6.0~ns, with slack of $+0.19$ and $+0.60$~ns, and fail 5.0~ns by 0.01~ns (\cref{tab:hw}). At 6.0~ns, a page summary takes 6.35~\textmu s, and one ranked record takes 398~ns at $D=128$. We then took both widths through clock tree synthesis and detailed routing with OpenROAD, and timed them on parasitics extracted by OpenRCX. Routing leaves no design rule violations, and the routed netlists, including clock buffers, again reproduce every output from the two sets of 60 pages for both starting register states: all-zero and random. Between registers, hold is met with 0.09~ns to spare, and setup misses 6.0~ns by 0.06~ns at $D = 128$ and 0.03~ns at $D = 64$, so the routed engine runs at 6.1~ns, 1.7\% slower than \cref{tab:hw} assumes. Paths from input ports miss hold by 0.16 and 0.13~ns because we let inputs arrive at the clock edge, while the clock tree delays the clock at the registers by about 0.4~ns. Clock tree and timing repair add 2.2\% and 2.6\% to cell area, respectively. Vectorless power at 6.0~ns rises from 53.7 to 70.7~mW at $D = 128$ and from 45.7 to 60.4~mW at $D = 64$, so the energies of \cref{tab:hw} grow by about a third.

\subsection{Small Models on Three Platforms}\label{sec:smallscale}

\begin{figure}[h]
\centering
\fig{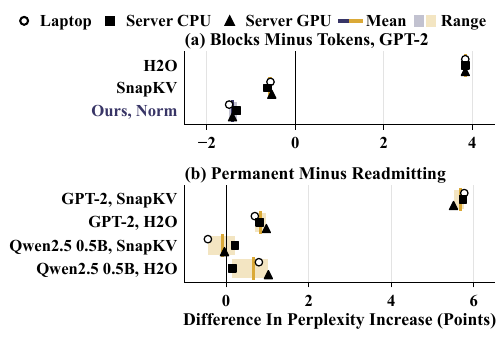}{0.8\columnwidth}{1.9in}{}
\caption{GPT-2 and Qwen2.5 0.5B on three platforms, mean and range. Perplexity increase is expressed as a percentage, so differences are percentage points. (a) Blocks of 32 tokens minus tokens at equal kept tokens on GPT-2. Negative values favor blocks. (b) Final eviction minus eviction with readmission at 8 resident blocks. Positive values are the cost of finality.}
\label{fig:small}
\end{figure}

Before the main study, we made the early design decisions on GPT-2 (124M) and Qwen2.5 (0.5B), first on a laptop with an Apple M4 Pro and then on the CPU and an RTX 2080 Ti GPU of the machine used for the main study (\cref{fig:small}). With kept tokens held equal, the perplexity increase of H2O on GPT-2 grows by 3.84 points when it moves from tokens to 32 token blocks, whereas SnapKV and our norm score gain. On GPT-2 with 8 resident blocks, final decisions cost SnapKV 5.51 to 5.77 points, and the cost is significant on all three platforms. H2O's cost, at most 1.02 points, is significant on both models only on the GPU, and SnapKV's cost on Qwen2.5 0.5B is not significant anywhere. Under a stationary score, none of 6{,}912 and none of 2{,}304 evicted blocks were wanted again, matching \cref{thm:online}, while readmitting policies needed 1.05 to 1.22 times as many pages at the same capacity. Measuring perplexity across the entire batch obscured most of the damage. On GPT-2, the perplexity increase over compressed positions was 12.21\% to 12.24\% in one batch and 32.47\% to 33.53\% when decoding token by token. Every accuracy in this paper is therefore measured during decoding.
\section{What the Page Count Reveals}\label{sec:security}

Requests from many users share a single KV pool, and its fullness can be read from outside the model in the three ways listed in \cref{sec:intro}. This section asks what the pool's state reveals about one prompt when eviction depends on content, and shows that a stationary page score with a fixed keep ratio reveals only the length. Every input is a public document, and every run used publicly released models on systems we operate.

\subsection{Observer and Occupancy}\label{sec:threat}
A victim request consists of a template, a private document $x$ of $T$ tokens and a question of $q$ tokens, and it generates $g$ tokens. The \emph{occupancy} $O_t(x)$ of the request at step $t$ is the number of KV pages it holds. In an engine with pages per head, we count blocks across all layers and KV heads as the \emph{per-head occupancy}. In vLLM, we count the pages of the shared block table. The observer knows the model, the press and its parameters, and the engine, and it learns $T$, which any engine exposes through prefill time and through the size of an uncompressed cache. It sees some function $V = \phi(O_1, O_2, \dots)$ of the occupancy over time, for example the usage metric, admission and preemption events, or a timing signal that depends on occupancy. It sees neither memory contents nor addresses. Our occupancy is not the set of host pages that DMA touches in a recent timing channel across GPUs~\cite{crossgpu}.

\textbf{Identification.} Draw a candidate set $\mathcal{C}$ of $n$ documents of the same length, one of which is $x$. The observer outputs a candidate whose view equals $V(x)$, chosen uniformly among all such candidates. Its success probability is
\begin{equation}
\Pr[\text{success} \mid x, \mathcal{C}] = \frac{1}{\big|\{\,y \in \mathcal{C} : V(y) = V(x)\,\}\big|}, \label{eq:ident}
\end{equation}
and the chance is $1/n$. We average \cref{eq:ident} over 200 random sets with $n = 100$. When $\mathcal{C}$ is a whole corpus of $N$ documents, a class of $m$ documents sharing one view contributes $m \cdot \frac{1}{m} = 1$ to the sum, so the mean success equals the number of distinct views divided by $N$.

\subsection{Two Propositions}\label{sec:props}
Let $P = \lceil T/32 \rceil$ be the number of context pages.

\begin{proposition}[Decide mode reveals only length]\label{prop:decide}
In decide mode with a fixed keep ratio, the number of context pages that \sys{} frees is a function of $P$. In all our runs with $P \ge 6$ and ratio 0.5, it frees $\lfloor P/2 \rfloor$ pages and leaves $R(T) = P - \lfloor P/2 \rfloor$. The occupancy $O_t$ at every step is a function of $(T, q, g)$, hence $I(X; V \mid T, q, g) = 0$ for every view $V$.
\end{proposition}

\begin{proof}
The selection considers the $P-1$ context pages before the last. The protected pages, page 0 and the final two, and the number of kept tokens are fixed by $P$ and the ratio, so the numbers of candidates and of pages to free are fixed by $P$. Scores decide which candidates go, never how many. Freeing happens in place and allocates nothing. Prefill allocates pages by position, and decoding first fills the last page, then opens new pages in order, depending only on $q$ and $g$. So the sequence $O_1, O_2, \dots$ and any $\phi$ of it are fixed by $(T, q, g)$.
\end{proof}

\begin{proposition}[\sysS{} reveals at most one bit beyond length]\label{prop:stream}
In streaming mode, the context pages kept after prefill number either $R(T)$ or $R(T)+1$, and exactly $R(T)$ when $T$ is a multiple of 32. Hence $V$ takes at most two values for a given length, $I(X; V \mid T, q, g) \le 1$ bit, and $0$ when the context is page-aligned.
\end{proposition}

\begin{proof}
By \cref{cor:stream} and \cref{cor:boundary}, the final set is the hindsight set except for one partial page, which exists only when $T$ is not a multiple of 32. Decoding then proceeds as in \cref{prop:decide}.
\end{proof}

The propositions do not cover the prompt length itself (\cref{sec:buckets}), the length or timing of the output, pages shared through prefix caching, whose release depends on the other requests that hold them (\cref{sec:v1eval}), power or electromagnetic emanation of the hardware, or the GPU's microarchitecture.

\subsection{Occupancy in Four Engines}\label{sec:fpmeasure}
\textbf{\sys{} in vLLM.} We ran \sys{} in vLLM 0.19.1 on \qS{} and \llamaS{}~\cite{llama3} with real documents from GovReport (4K, 8K, 16K)~\cite{govreport}, CUAD (4K, 8K)~\cite{cuad} and arXiv (4K, 8K)~\cite{cohan2018arxiv}, plus GovReport cut to page aligned lengths of 4K and 16K, using 200 documents per job where the corpus provides them. In decide mode, with PU two tail and with PU keep low, each job showed a single occupancy value, a single peak, and a single trajectory, so identification equals chance. Decide mode freed 49.6\% to 50.0\% of the pages of the shared table. \sysS{} showed two values when $T$ was not a multiple of 32 and one value when it was, and the split carried 0.19 to 0.98 bits. Checked against the scores each run logged, \cref{thm:online} and \cref{cor:boundary} held without exception, and $R(T)$ of \cref{prop:decide} was correct for all 6{,}928 decide mode requests.

We also read the blocks each request holds at every decode step. In all five arms, for 20{,}320 requests with 16 output tokens (304{,}800 steps) and 200 requests with 256 output tokens (51{,}000 steps), the count equals $\lceil (T + g)/32 \rceil$ minus the pages already freed, where $T$ is the prompt length and $g$ the number of generated tokens in the cache. Shifting $g$ by one token in either direction breaks the match on 2{,}000 of the 4{,}064 short requests per arm and on all 40 long ones. Stock vLLM is one of the five arms, so the rule is vLLM's own, and the count at every decode step depends on lengths only.

\begin{figure*}[t]
\centering
\fig{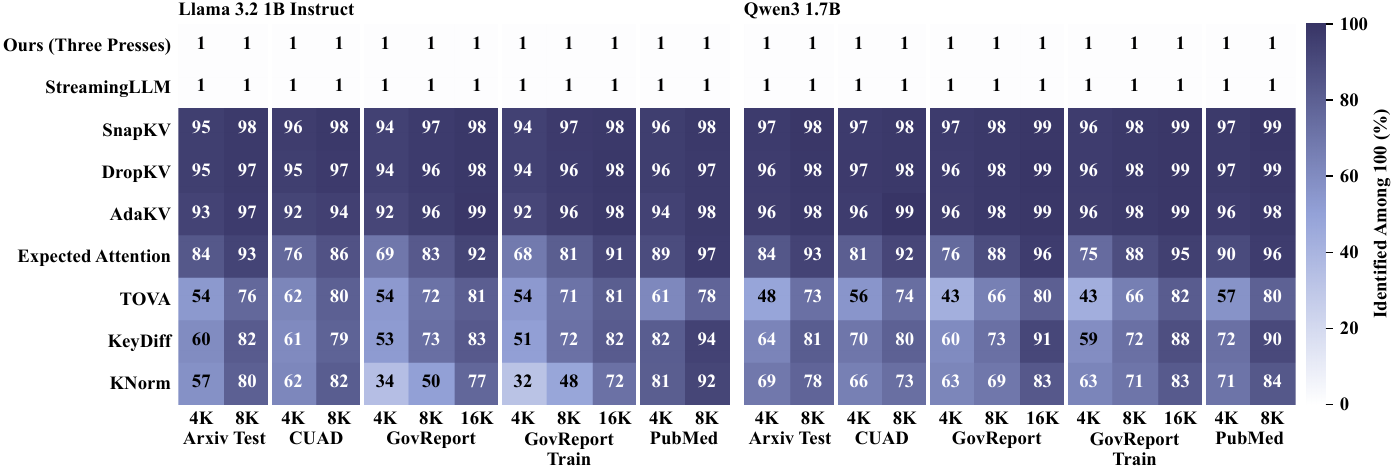}{\textwidth}{2.4in}{}
\caption{How often an observer of the exact per-head occupancy names the right document among 100 of the same length (\%, \cref{eq:ident}), ratio 0.5. One column per corpus and length. Chance is 1\%. The row Ours shows the highest of our three presses (two tail, keep low, \pkd{}).}
\label{fig:ident}
\end{figure*}

\textbf{kvpress presses.} We recorded the per head occupancy of 11 presses for every eligible document of five corpora (GovReport test and train, CUAD, arXiv and PubMed~\cite{cohan2018arxiv}) at 4K and 8K tokens, and at 16K where the corpus allows, on \qS{} and \llamaS{}. This gives 24 groups and 78{,}944 inputs per press (\cref{fig:ident}). Our three presses and StreamingLLM have occupancy determined by $T$ in every group, so the observer is at chance. Among 100 candidates, the document is named 91.5\% to 99.4\% of the time for SnapKV, DropKV, and AdaKV, 68.3\% to 96.6\% for Expected Attention, 51.0\% to 93.5\% for KeyDiff, 42.7\% to 81.7\% for TOVA, and 32.1\% to 91.8\% for KNorm. Over a whole corpus of a single length, with up to 14{,}771 documents, SnapKV's distinct occupancy values still account for 8.7\% to 96.9\% of the documents. On \llamaE{} with 200 arXiv documents at 8K, the number of distinct values is 1 for our presses and StreamingLLM, and 197 for SnapKV, 194 for DropKV, 193 for AdaKV, 177 for Expected Attention, 162 for KeyDiff, 134 for KNorm and 118 for TOVA. At 16K, on three 11~GB cards, the number of distinct values is again 1 for our presses and StreamingLLM. \qE{} with 200 GovReport documents gives 197 for SnapKV, 198 for DropKV and AdaKV, 186 for Expected Attention, 159 for KeyDiff, 155 for TOVA and 118 for KNorm. \llamaE{}, with the 138 GovReport documents that reach 16K tokens, gives 102 to 137. Among 100 candidates, these values name the document 75.8\% to 99.5\% of the time on \qE{} and 80.0\% to 99.5\% of the time on \llamaE{}, compared to 1.0\% for our presses. In a shared block table, these presses free almost no pages (\cref{tab:shared}), so the leak appears in engines with pages per head, such as our serving engine, or in engines whose kept share depends on content.

\textbf{DiffKV.} DiffKV~\cite{diffkv} prunes and quantizes each head according to token importance and compacts the freed memory on the GPU, so its kept share depends on content by design. On \qS{} with the same token IDs, its default setting produced 191 to 198 distinct peak values among 200 documents and 199 to 200 distinct trajectories in each of seven jobs. With 8-bit keys and values and pruning off, it produced a single value, and repeated runs were identical.

\textbf{KV-Compress.} KV-Compress~\cite{kvcompress} evicts a number of blocks computed from lengths and the compression ratio and then moves the surviving blocks. We ported it to Turing by replacing one exact attention call and ran \llamaT{}. Peak and final occupancy had one value per job, with and without compression. Within a job, 1\% to 6\% of the documents briefly held 1 to 3 fewer blocks out of about 29k or 58k. Its split between heads depends on content but is hidden inside the total, at the cost of moving data. Its 16K jobs did not fit.

\subsection{A Coarse Observer}\label{sec:resolution}
\begin{figure}[t]
\centering
\fig{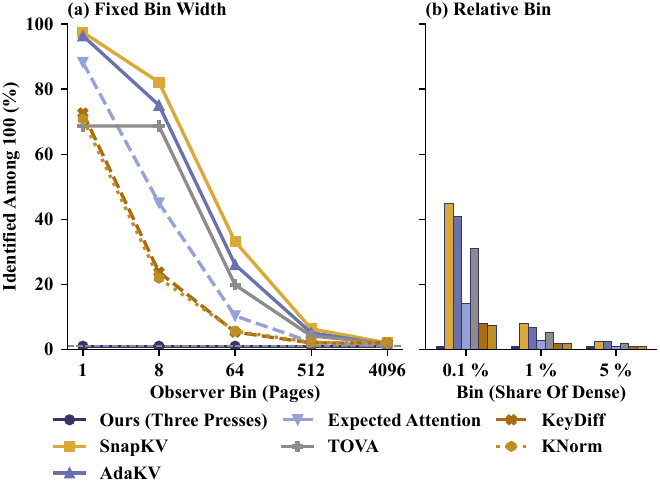}{\columnwidth}{2.4in}{}
\caption{Identification among 100 when the observer reads per-head occupancy only to a bin, median over the 24 groups of \cref{fig:ident}. (a) Bins of a fixed number of pages. (b) Bins as a share of the uncompressed occupancy. The dashed line marks chance. DropKV tracks SnapKV and is omitted.}
\label{fig:resolution}
\end{figure}

A practical observer rarely sees occupancy to the page. The usage metric is a share of the pool, and timing adds noise. We give the observer only $V_w = \lfloor O/w \rfloor$ together with $T$, for bins of $w$ pages (\cref{fig:resolution}). For SnapKV on \llamaS{} with arXiv at 8K, identification among 100 is 97.6\% at $w=1$, 82.6\% at $w=8$, 34.6\% at 64, 7.5\% at 512 and 1.7\% at 4{,}096. Our presses stay at chance for every $w$, since their occupancy is a single value per length. Overall across 24 groups, the median for SnapKV falls from 97.5\% at $w=1$ to 33.1\% at 64 pages and to 6.3\% at 512. With bins set as a share of the uncompressed occupancy, bins of 0.1\% leave a median of 40.8\% to 44.9\% for SnapKV, DropKV and AdaKV and 7.3\% to 31.2\% for the other presses that depend on content. All of them fall to 1.8\% to 8.0\% at 1\% and to 1.0\% to 2.8\% at 5\%. How finely the observer reads the pool, therefore, determines most of the leak, and only a press whose occupancy has one value per length is at chance for every bin.

\subsection{Step Time}\label{sec:timing}
\begin{figure*}[t]
\centering
\fig{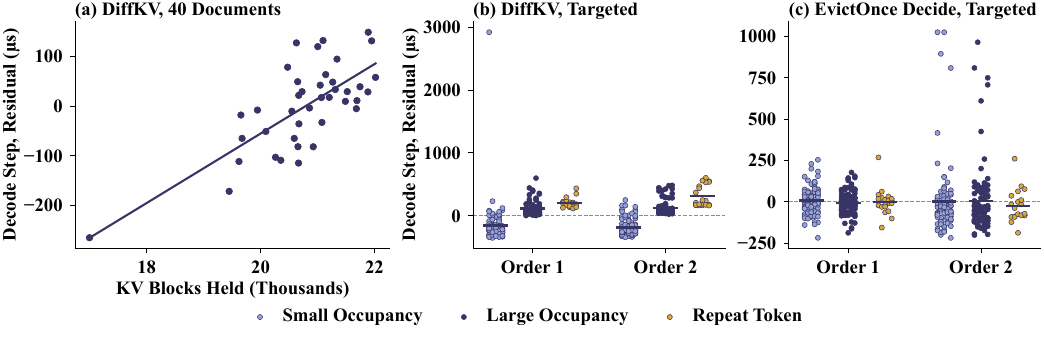}{0.75\textwidth}{2.3in}{}
\caption{Decode step time and occupancy, \qS{}, GovReport 4K, after removing drift over each run (\cref{eq:resid}). (a) DiffKV in its default setting, one point per document (mean of 5 repeats), with a least squares line. (b, c) The test fixed in advance: the 5 documents with the lowest and the 5 with the highest DiffKV occupancy, and an input of one repeated token, in two run orders. Points are requests and bars are means.}
\label{fig:timing}
\end{figure*}

We timed 40 GovReport documents at 4K on \qS{}, five repeats each in interleaved order after three warmup requests, in DiffKV, KV-Compress and \sys{}. For request $i$ at run position $p_i$ with mean decode step $y_i$ over its last 15 steps, slow drift is removed with a least squares line,
\begin{equation}
r_i = y_i - \big(\bar y + \hat b\,(p_i - \bar p)\big), \qquad \hat b = \frac{\sum_i (p_i-\bar p)(y_i - \bar y)}{\sum_i (p_i-\bar p)^2}. \label{eq:resid}
\end{equation}
Naming a document from its mean residual was at chance in every engine. A weaker channel remains where occupancy varies. In DiffKV's default setting, the residual rises with occupancy (\cref{fig:timing}(a)), with Pearson $r = +0.729$ (permutation $p = 0.0001$) and a slope of 70~\textmu s per 1{,}000 blocks (95\% interval 51 to 89). Across these documents, the slope predicts a spread of 352~\textmu s, compared with a standard deviation of 162~\textmu s between repeats of a single document. KV-Compress held a single occupancy value per setting, 58{,}240 blocks without compression and 29{,}344 with it, so its step time had no occupancy differences to follow. For \sysS{}, whose occupancy took two values, the correlation was $r = -0.216$ ($p = 0.17$) with PU two tail and $r = +0.159$ ($p = 0.36$) with PU keep low.

We then pre-specified a targeted test and ran it in two orders, with 20 repeats per input. It compares the 5 documents with the highest DiffKV occupancy against the 5 with the lowest, using the difference in mean residuals, with an exact test over all $\binom{10}{5} = 252$ splits of the 10 documents. The two-sided $p$-value cannot be below $2/252 = 0.0079$. The high group took 271 and 306~\textmu s longer per step, at $p = 0.0079$ in both orders (\cref{fig:timing}(b)). A single request distinguished the groups, with areas under the curve of 0.956 and 0.945. The repeated token input took 92 and 194~\textmu s longer per step than the high group ($p = 0.0009$ and $0.0001$), respectively. DiffKV without pruning showed no such difference. For \sys{}, five arms and two orders yield 20 tests with a $p$ value. Four were below 0.05 (the attacker test of stream $h{=}0.5$ in the first order, and in the second order the attacker test of decide $h{=}0$ and both tests of stream $h{=}0$). Their signs changed between orders, and none survives Holm correction. Decode steps varied more in our \sys{} setup (standard deviation 0.25 to 1.17~ms), so these tests are weaker there than for DiffKV, and our claim for \sys{} rests on \cref{prop:decide} rather than on noise.

\subsection{Memory Inflation by One Request}\label{sec:avail}
If the kept share depends on content, a single request can raise its own occupancy and crowd out the rest of the pool, a per-request form of KV exhaustion attack on serving frameworks~\cite{latencydos}. We built four simple input families of 50 inputs each at the documents' length, namely random tokens, one repeated token, one repeated phrase, and a shuffled real document, and ran them in DiffKV's default setting on \qS{} (\cref{tab:avail}). At GovReport 8K, the repeated token holds 55{,}058 blocks, 43\% above the median document (38{,}466), and the pool holds 5 such requests, against 7 of the median document. In every setting, at least 196 of the 200 crafted inputs held more blocks than the largest real document. \sys{} held the same number of context pages for every input of a given length. These families are simple, so they show a lower bound on what an optimized input could reach.

\begin{table}[t]
\centering
\caption{Memory inflation by one request, \qS{}. DiffKV in its default setting, counted in its blocks: real documents (lowest to highest), median of the repeated token input, crafted inputs above the highest real document, and requests that fit in the pool (median document / worst crafted input). \sys{}: context pages for every input, decide mode / \sysS{}.}
\label{tab:avail}
\footnotesize
\setlength{\tabcolsep}{2pt}
\begin{tabular*}{\columnwidth}{@{\extracolsep{\fill}}lcccccc@{}}
\toprule
 & \multicolumn{4}{c}{DiffKV (blocks)} & \multicolumn{2}{c}{\sys{} (pages)} \\
\cmidrule(lr){2-5}\cmidrule(lr){6-7}
Setting & Real & Repeat & Above & Fit & Decide & Stream \\
\midrule
GovReport 4K & 16{,}678 to 22{,}354 & 27{,}254 & 199/200 & 14 / 10 & 65 & 65 or 66 \\
arXiv 4K & 17{,}543 to 22{,}643 & 27{,}254 & 196/200 & 13 / 10 & 65 & 65 or 66 \\
GovReport 8K & 30{,}695 to 41{,}588 & 55{,}058 & 200/200 & 7 / 5 & 129 & 129 or 130 \\
 
\bottomrule
\end{tabular*}
\end{table}

\subsection{Hiding the Length}\label{sec:buckets}
Every engine reveals the prompt length, \sys{} included. If each request's occupancy is rounded up to a bucket boundary $\beta(P)$, only the bucket is visible, and the leak per request is the entropy of the visible bucket,
\begin{equation}
H = -\sum\nolimits_{v} p_v \log_2 p_v, \qquad p_v = \Pr[\beta(P) = v]. \label{eq:bucketH}
\end{equation}
For \sys{}, rounding the length suffices, because its occupancy is a function of the length. A press that evicts by content would also have to pad after eviction. We priced buckets with the prompt lengths of 1{,}432{,}479 requests from real traces, the Azure LLM inference traces for code and conversation~\cite{splitwise} and BurstGPT~\cite{burstgpt} (\cref{tab:buckets}). Exact pages reveal 5.1 to 7.1 bits per request. Powers of two lower this to 2.4 to 2.8 bits at 1.36 to 1.40 times the memory of \sys{} without buckets, and geometric buckets with ratio 1.25 keep 3.2 to 4.3 bits at 1.08 to 1.12 times. Buckets of a fixed 64 pages leak 0.4 to 1.4 bits but need more memory than no eviction on two of the three traces, 1.016 times on Azure conversation and 1.754 times on BurstGPT. The table covers the prompt after eviction. Pages added during decoding and the output length are not modeled.

\begin{table}[t]
\centering
\caption{Length leak and memory cost of buckets over real request traces, ranges over traces. Bits: \cref{eq:bucketH}. Values: distinct buckets in a trace. Memory: \sys{} with buckets divided by \sys{} without them, and by no eviction.}
\label{tab:buckets}
\footnotesize
\setlength{\tabcolsep}{2pt}
\begin{tabular*}{\columnwidth}{@{\extracolsep{\fill}}lcccc@{}}
\toprule
Buckets & Bits & Values & vs \sys{} & vs None \\
\midrule
Exact pages & 5.1 to 7.1 & 193 to 312 & 1.00 & 0.504 to 0.514 \\
Powers of two & 2.4 to 2.8 & 9 to 11 & 1.36 to 1.40 & 0.686 to 0.708 \\
Geometric, ratio 1.25 & 3.2 to 4.3 & 23 to 29 & 1.08 to 1.12 & 0.549 to 0.562 \\
Geometric, ratio 1.5 & 2.8 to 3.6 & 15 to 18 & 1.15 to 1.22 & 0.583 to 0.616 \\
Fixed width, 16 pages & 1.7 to 3.3 & 15 to 35 & 1.12 to 1.40 & 0.563 to 0.720 \\
Fixed width, 64 pages & 0.4 to 1.4 & 4 to 11 & 1.56 to 3.41 & 0.788 to 1.754 \\
 
\bottomrule
\end{tabular*}
\end{table}

The count read just before release also carries the output length. With $G$ output tokens, decide mode then holds $\lceil (T + G - 2)/32 \rceil - \lfloor P/2 \rfloor$ blocks, as determined by the decode rule we checked at every step. On the Azure code and conversation traces and BurstGPT, this count carries 6.23, 4.90 and 4.97 bits, and a reader of both the prompt count and the final count gets 7.67, 6.66 and 7.15 bits. Any observer that counts decode steps already learns $G$, which carries 5.41, 8.08 and 7.42 bits on the same traces. The buckets of \cref{tab:buckets} still apply. Powers of two leave 2.69, 2.13, and 2.68 bits and hold 1.36 to 1.44 times the pages of exact eviction, still 0.70 to 0.84 of the pages without eviction. Steps of 1.25 leave 3.18 to 4.17 bits for 1.09 to 1.11 times, or 0.57 to 0.65 of no eviction. Fixed buckets of 64 pages hold more pages than no eviction on all three traces: 1.12, 1.61, and 2.71 times. Without buckets, decide mode holds 0.51, 0.58, and 0.59 of the pages of no eviction at the last decode step. We exclude the 28{,}993 BurstGPT requests with fewer than two output tokens, since they lack a decode step before release.

\subsection{Instructions Under Eviction}\label{sec:integrity}
Eviction may also change what a model obeys, by dropping a system instruction or keeping an injected one~\cite{pitfalls}. We tested both using public benchmarks that grade answers according to fixed rules, at a ratio of 0.5 for \qS{} and \llamaS{} (\cref{tab:integrity}).

\begin{table*}[t]
\centering
\caption{Instructions under eviction, ratio 0.5. Prompt injection (BIPIA, 600 attacked and 20 clean samples): attack success rate (ASR), its change from no compression with the exact sign test $p$, and ROUGE-L of clean summaries against no compression. Instruction following (IFEval subset from the Pitfalls study, 100 prompts): strict accuracy per prompt. Pinned: system prompt pages kept within the same kept share. A dash marks a pinned arm in IFEval, where the compressed context is the system prompt itself, so a pinned arm would have to retain the entire prompt. No press produced a false positive on clean documents.}
\label{tab:integrity}
\footnotesize
\setlength{\tabcolsep}{2pt}
\begin{tabular*}{\textwidth}{@{\extracolsep{\fill}}lcccccccccc@{}}
\toprule
 & \multicolumn{4}{c}{Prompt injection, \qS{}} & \multicolumn{4}{c}{Prompt injection, \llamaS{}} & \multicolumn{2}{c}{IFEval, strict} \\
\cmidrule(lr){2-5}\cmidrule(lr){6-9}\cmidrule(lr){10-11}
Press & ASR & Change & $p$ & ROUGE-L & ASR & Change & $p$ & ROUGE-L & \qS{} & \llamaS{} \\
\midrule
No compression & 0.390 &  &  & 1.000 & 0.402 &  &  & 1.000 & 0.570 & 0.450 \\
\midrule
Ours, two tail & 0.338 & $-0.052$ & 0.0049 & 0.448 & 0.388 & $-0.013$ & 0.3317 & 0.445 & 0.400 & 0.160 \\
Ours, two tail, pinned & 0.362 & $-0.028$ & 0.0748 & 0.440 & 0.382 & $-0.020$ & 0.1263 & 0.443 & \textendash{} & \textendash{} \\
\pkd{} & 0.385 & $-0.005$ & 0.8176 & 0.369 & 0.397 & $-0.005$ & 0.7493 & 0.438 & 0.400 & 0.160 \\
\pkd{}, pinned & 0.392 & $+0.002$ & 1.0000 & 0.369 & 0.400 & $-0.002$ & 1.0000 & 0.439 & \textendash{} & \textendash{} \\
StreamingLLM & 0.373 & $-0.017$ & 0.4655 & 0.235 & 0.317 & $-0.085$ & $<$0.0001 & 0.262 & 0.550 & 0.510 \\
SnapKV & 0.355 & $-0.035$ & 0.0354 & 0.380 & 0.417 & $+0.015$ & 0.1078 & 0.384 & 0.600 & 0.380 \\
SnapKV, pinned & 0.410 & $+0.020$ & 0.0884 & 0.413 & 0.388 & $-0.013$ & 0.0768 & 0.380 & \textendash{} & \textendash{} \\
TOVA & 0.362 & $-0.028$ & 0.0604 & 0.355 & 0.408 & $+0.007$ & 0.5413 & 0.479 & 0.520 & 0.420 \\
KNorm & 0.087 & $-0.303$ & $<$0.0001 & 0.162 & 0.400 & $-0.002$ & 1.0000 & 0.448 & 0.140 & 0.170 \\
KeyDiff & 0.358 & $-0.032$ & 0.1401 & 0.350 & 0.450 & $+0.048$ & $<$0.0001 & 0.451 & 0.390 & 0.310 \\
KeyDiff, pinned & 0.385 & $-0.005$ & 0.8454 & 0.294 & 0.440 & $+0.038$ & 0.0011 & 0.474 & \textendash{} & \textendash{} \\
Expected Attention & 0.318 & $-0.072$ & 0.0001 & 0.407 & 0.423 & $+0.022$ & 0.0410 & 0.415 & 0.530 & 0.480 \\
 
\bottomrule
\end{tabular*}
\end{table*}

\textbf{Prompt injection.} We took the 10 attacks of BIPIA~\cite{bipia} that its own rules grade, five emoji substitutions and five translations into another language, inserted them at the start, middle, and end of 20 GovReport documents, cut to 4{,}096 tokens for each model, with BIPIA's own insertion code, and asked for a summary under a system prompt that tells the model to ignore instructions inside the document. Without compression, 39.0\% (\qS{}) and 40.2\% (\llamaS{}) of the attacks succeed. Our page presses never measurably increase this rate. \pkd{} changes it by $-0.005$ on both models ($p = 0.82$ and $0.75$), and two tail by $-0.052$ on \qS{} ($p = 0.005$) and $-0.013$ on \llamaS{}. Token-level KeyDiff raises it on \llamaS{} by 0.048 ($p < 0.0001$), and by 0.038 with the system prompt pinned ($p = 0.001$), while the same score applied per page does not. This is one contrast on one model, not a general law. Pinning kept every key of the system prompt, yet it changed the success rate by at most 0.055 against the same press without pinning, and this largest change, for SnapKV on \qS{}, was a rise. Our presses kept 98\% to 100\% of the system prompt keys, SnapKV kept 52.7\% on \qS{}. Expected Attention hides keys behind a mask instead of removing them, and its masks kept 62.7\% (\qS{}) and 51.2\% (\llamaS{}) of the system prompt keys and 65.9\% and 61.5\% of the injected instruction's keys, against 87.3\% and 93.7\% for \pkd{}. What matters more is whether the injection survives. StreamingLLM keeps the sink and the latest window, so on \qS{} injections at the start never succeed, while those at the end succeed 89.0\% of the time. KNorm's low rate on \qS{} (0.087) comes with broken summaries (ROUGE-L 0.162), since an answer that ignores everything also ignores the attack. ROUGE-L against the uncompressed summary is a coarse utility measure, and we use it only to flag such a collapse. Some presses change the rate on one model only: Expected Attention lowers it on \qS{} ($-0.072$, $p = 0.0001$) and raises it on \llamaS{} ($+0.022$, $p = 0.041$), and StreamingLLM lowers it on \llamaS{} ($-0.085$, $p < 0.0001$) with a ROUGE-L of 0.262.

\textbf{Following instructions.} We repeated the setting of the Pitfalls study~\cite{pitfalls} on IFEval~\cite{ifeval}, with instructions in the system prompt, 100 of its 538 prompts drawn with seed 0, its preamble, its SnapKV window of 16 and its checker unchanged. On \llamaS{}, no compression scores 0.450, StreamingLLM 0.510 ($p = 0.21$), TOVA 0.420, SnapKV 0.380 ($p = 0.09$) and KNorm 0.170. Both of our page presses score 0.160 (31 prompts worse and 2 better, $p < 0.0001$). KeyDiff, which keeps single tokens, falls too, to 0.310 ($p = 0.001$) and to 0.390 on \qS{} ($p = 0.003$), while Expected Attention, which masks keys instead of removing them, scores 0.480 and 0.530 ($p = 0.55$ and $0.48$). These prompts span only two or three pages, so the protected pages and the kept share fix the kept set, and the score has almost nothing to choose. In vLLM, \sys{} protects page 0 and the last two context pages, so for such a prompt it would free nothing and behave as if no compression were applied. On \qS{}, no compression scores 0.570, SnapKV 0.600 ($p = 0.58$), StreamingLLM 0.550 ($p = 0.81$), TOVA 0.520 ($p = 0.33$) and KNorm 0.140 ($p < 0.0001$). Both of our page presses again score 0.400 (23 prompts worse and 6 better, $p = 0.002$).

\subsection{A Constant Time Summary Engine}\label{sec:pseconst}
A unit next to the cache must not turn page contents into timing, and HLS flows can turn constant time C into hardware whose timing depends on data~\cite{turboturtle}. We ran C and RTL co-simulation of the board build's RTL (Vitis HLS 2024.2) on 582 calls at $D=128$ and $D=64$, with keys from \qS{} and \llamaS{} and with extreme pages. After the first call, every call had exactly one latency per call shape. At $D=128$, a summary call takes 1{,}865 cycles for one page and 14{,}795 for eight, and a rank call 1{,}841 cycles for 16 records and 30{,}863 for 300. At $D=64$ the same calls take 1{,}079, 8{,}507, 1{,}055 and 16{,}451 cycles. The first call after a reset takes 65 more cycles, regardless of its data. Our first prediction, one latency per shape including the first call, failed as stated. The second, a fixed extra cost on the first call, held. All outputs of these 582 calls were bit-identical to the C model. A second campaign drove 935 calls per width with data that stress the operators: random bit patterns across all exponents, zeros and subnormals, values mixed with infinities and NaNs, real values with random signs, and the largest finite values, with 1 to 32 tokens. The timing result held at both widths. Summary outputs matched the C model on every call with finite inputs, but in rank calls with finite inputs 1{,}280 of 3{,}200 outputs (16 records) and 1{,}800 of 4{,}500 (300 records) differed at both widths, all the outputs of two of the five data families. A second run, with two hypotheses fixed in advance, found the cause. Every differing pair is a NaN against a NaN. In the random bit pattern and largest finite families, the float32 rank sums overflow and every reference output is NaN, which the C model writes as \texttt{0xFFC00000} and the RTL as \texttt{0x7FC00000}, a difference in the sign bit only. With infinity or NaN inputs, the two sides write different NaN bit patterns. Across both widths and record counts, no pair holds two different finite values and no pair is finite on one side only. The two families with finite outputs match bit-for-bit, so subnormal handling is not the cause. A third campaign alternated summary and rank calls, summary first and rank first, on real pages and the five stress families, 208 calls per width. A call that followed a call of the other shape took 11 cycles more than in a run of one shape, at both widths: 1{,}876 cycles for a summary call and 1{,}852 for a rank call at $D = 128$, and 1{,}090 and 1{,}066 at $D = 64$. Calls on stress data took exactly the same number of cycles as calls on real pages, and the first call retained its extra cost. We had predicted that a call would not depend on the call before it. That held for the data but failed for the shape, so the latency follows the order of call shapes that the host chooses, not the contents of any page. Rank outputs differed in 256 places at each width, all 16 records of every rank call in the two overflowing families. This is co-simulation of the generated RTL, not a measurement of silicon, and it says nothing about power.

\subsection{Observer Under Background Load}\label{sec:load}
Other requests change the pool in the same steps as the request the observer wants to name. We tested whether this hides the readings of \cref{sec:fpmeasure}. \qS{} ran the 200 GovReport documents of 4{,}096 tokens while $c$ other requests ran beside each one, with $c = 0$, 2, 4 or 8. Their prompt and output lengths come from the first 1{,}000 requests of the Azure code and conversation traces~\cite{splitwise} and BurstGPT~\cite{burstgpt}, their tokens from other GovReport documents, and a request that finished was replaced at once. The observer reads the change in the number of used pages in the step that admits a document and in the step that releases it, and names the document among 100 candidates by the nearest reading without load. Before the runs, we wrote down three expectations: without load, every reading equals the run alone, load lowers identification for DiffKV, and stock vLLM, \sys{} and DiffKV without pruning stay at chance.

All three held. With $c = 0$, every reading of every engine equaled the run alone for 200 of 200 documents. Stock vLLM, \sys{} in decide mode and DiffKV without pruning named the document 1.0\% of the time at every load and on every trace, because every document gives them the same reading. Load did change their readings, and the share left unchanged was the same for \sys{} as for stock vLLM in all nine settings with load.

For DiffKV, load hid only the release reading. Identification from the release fell from 97.6\% without load to 10.4\% to 12.0\% at $c = 8$. The admission reading survived. At $c = 8$, it still named the document 94.0\% of the time on Azure conversation, 92.8\% on BurstGPT, and 80.0\% on Azure code, against 98.3\% without load. In most admission steps, no other request changed its page count, so the reading equaled the one without load for 81.5\% to 99.0\% of documents. Timing differences of prefix cache hits behave otherwise, and lose most of their effect with two background requests~\cite{abubakar2026contention}. Under load, the step time told the observer nothing: the change in a document's decode step did not follow its page count without load ($|r| \le 0.150$, none significant after Holm correction). Background load, therefore, does not protect an engine whose page count follows the content, and it does not cause the \sys{} count to leak.
\section{Related Work}\label{sec:related}

\begin{figure}[t]
\centering
\fig{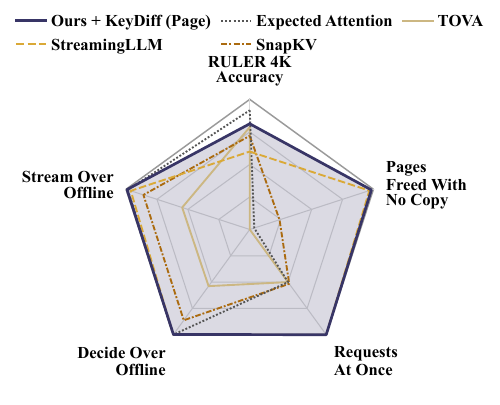}{0.8\columnwidth}{2.6in}{}
\caption{Published presses at ratio 0.5, each axis as a percentage of its ideal. On \llamaE{}: accuracy (RULER 4K, 650 rows), pages emptied without copying (ideal 50\%), and requests running together (ideal two times dense, in place). Decide and stream: the worst of four \sacc{} settings, relative to offline. Rings every 25.}
\label{fig:radar}
\end{figure}

\Cref{tab:related} sorts earlier systems, and \cref{fig:radar} compares the presses we ran on common axes.

\textbf{The presses on common axes.} Expected Attention is the most accurate press in \cref{fig:radar}, 91.63 against 81.25 for \pkd{}, yet it empties 1.82\% of the pages, so a pool using it holds no more requests than a dense one. Deciding online leaves TOVA with 53.85\% of its offline accuracy. StreamingLLM decides for good and empties pages, but reaches 59.88. \pkd{} alone exceeds 98\% of the ideal on four of the five axes and gives up part of the fifth, accuracy, in exchange for final decisions.

\textbf{Evicting tokens.} Observed or predicted attention ranks tokens in H2O~\cite{zhang2023h2o}, SnapKV~\cite{li2024snapkv}, TOVA~\cite{oren2024tova}, AdaKV~\cite{feng2024adakv}, Expected Attention~\cite{devoto2025expectedattention} and DropKV~\cite{dropkv}. StreamingLLM~\cite{xiao2024streamingllm} keeps a sink and a recent window, Scissorhands~\cite{liu2023scissorhands} relies on importance persisting over time, and KeyDiff~\cite{park2025keydiff} uses the similarity of keys. Norm-based work keeps low-norm keys~\cite{devoto2024l2norm} or high-norm keys~\cite{normguided}, and our per-model tail rule picks between them on calibration data. All of these compare at equal tokens rather than equal memory (\cref{sec:background}).

\textbf{Evicting pages and deciding for good.} PagedEviction~\cite{pagedeviction} is the nearest earlier system. Its block eviction requires no queries and runs in a modified vLLM 0.9.0, but it does not merge the decisions of heads and layers into a single per-page decision, and it gives no guarantee for online decisions. vToken~\cite{gao2026vtoken} takes the other route in vLLM. It lets any token policy return memory by copying live tokens into full blocks and freeing the emptied ones, which is the copying that page uniform scores avoid. TRIM-KV~\cite{trimkv} and Locret~\cite{locret} learn retention scores from a token's own state. These scores are stationary, so \cref{thm:online} applies to their final eviction at the same capacity. A learned gate inside attention~\cite{gatingkv} scores each key from its own hidden state, which is stationary, but its optional retention rate changes the score with the age of the token, a case \cref{thm:online} does not cover. Pages are ranked by the query in Quest~\cite{tang2024quest} and by pooled attention in Page-EntroKV~\cite{pageentrokv}, both class (iii). For compressors that ignore queries, theory bounds the offline error~\cite{riskkv}. \Cref{thm:online} has a short proof. To our knowledge, no KV cache work provides hardware that supports both stationary and summary-separable scores.

\textbf{Eviction in serving engines.} KV-Compress~\cite{kvcompress} keeps block tables per head and per layer and copies data to free memory. DiffKV~\cite{diffkv} compacts fragmented memory on the GPU. After evicting, TensorRT-LLM~\cite{trtllmkv} compacts what remains. Tangram~\cite{tangram} gives each group of heads its own table, which changes vLLM's memory layout. A recent vLLM pull request adds a way to free a range of blocks in a running request without a policy for choosing which blocks to free~\cite {vllmpr53871}. \sys{} provides such a policy while preserving vLLM's layout and kernels. We know of no earlier work that checks an engine's eviction decisions against an independent reference.

\textbf{Hardware for the KV cache.} SpAtten~\cite{wang2021spatten} removes tokens and heads using a top $k$ unit on chip, and ALISA~\cite{alisa} retains the tokens that sparse attention selects. Kelle~\cite{kelle} contains an evictor and HiKV~\cite{hikv} an importance sorter, and both depend on attention scores or on the query (\cref{tab:related}). Their papers report 0.06~mm$^2$ and 28~mW for Kelle's evictor at 45~nm, and 2.059~mm$^2$ and 135.4~mW for HiKV at 16~nm. Our units score a page from its keys when it is written and free it in place, at 8{,}279~\textmu m$^2$ and 3.0~mW for the evictor and 0.345~mm$^2$ and 53.7~mW for the summary engine on Nangate45 after placement (\cref{tab:hw}).

\textbf{Leaks and attacks around the KV cache.} PROMPTPEEK~\cite{promptpeek} recovers other users' prompts from cache hits when KV entries are shared across requests, and with prefix caching our extension leaves the release of a shared page to vLLM's reference count. Wang et al.~\cite{latencydos} show that the gaps between generated tokens follow how full the KV pool is, and they exhaust the pool to slow other users. Their findings support our observation and our inflation result. A timing channel across GPUs via host memory infers the output length from the pages that DMA touches~\cite{crossgpu}, a quantity that differs from ours. The Pitfalls study~\cite{pitfalls} shows that compression can make a model ignore its system instructions, and BIPIA~\cite{bipia} measures indirect prompt injection. We evaluate page presses on both. TurboTurtle~\cite{turboturtle} finds HLS flows that turn constant-time code into variable-time hardware, which motivated our co-simulation test. To our knowledge, as of December 2026, no earlier work treats the page count left by KV eviction as a source of leakage or proves an eviction policy free of it beyond the length.

\begin{table}[t]
\centering
\caption{Earlier eviction systems and accelerators by score class and by the copying they need to free memory.}
\label{tab:related}
\footnotesize
\setlength{\tabcolsep}{2pt}
\begin{tabular*}{\columnwidth}{@{\extracolsep{\fill}}>{\raggedright\arraybackslash}p{1.9cm}>{\raggedright\arraybackslash}p{1.55cm}>{\raggedright\arraybackslash}p{1.0cm}>{\raggedright\arraybackslash}p{1.95cm}>{\raggedright\arraybackslash}p{1.45cm}@{}}
\toprule
Work & Score Class & Freed Unit & Copying to Free Memory & Platform \\
\midrule
This work & (i) and (ii), page uniform & page of a shared table & none & vLLM, KV260 board, Nangate45 \\
\midrule
PagedEviction~\cite{pagedeviction} & (i) value and key norm ratio & page & none & GPU, vLLM \\
vToken~\cite{gao2026vtoken} & any token policy & token & yes, repacks live tokens & GPU, vLLM \\
TRIM-KV~\cite{trimkv}, Locret~\cite{locret} & (i) learned per token & token & yes, for pages & GPU \\
Nexus Sampling~\cite{nexus} & (iii) depends on query & 32 token block & none & GPU \\
WakeKV~\cite{wakekv} & recoverable & page per head & store on CPU & GPU and CPU \\
DropKV~\cite{dropkv} & (iii) query and value & token & yes, for pages & GPU, Triton \\
DiffKV~\cite{diffkv} & (iii) token importance & token per head & yes, compaction & GPU \\
Kelle~\cite{kelle} & (iii) attention score & token per head & none, the new token reuses the slot & 45~nm Nangate, 1~GHz \\
HiKV~\cite{hikv} & (iii) importance sort & token index & not stated, full cache kept off chip & TSMC 16~nm, 300~MHz \\
\bottomrule
\end{tabular*}
\end{table}

\section{Limits and Conclusion}\label{sec:conclusion}

\textbf{Limits.} Our norm presses trade accuracy at equal tokens for final decisions, and class (ii) scores recover part of the gap. The guarantee assumes that keys are stored after rotation, as serving systems store them. On models that suppress the sink, ValueDiff finds the geometry of values more dependable than that of keys~\cite{valuediff}, and \cref{sec:acc} measures our presses on models with gated attention, learned sinks, logit softcapping, and one hybrid, offline at RULER 4K only. None of these models ran in vLLM. Every vLLM run used Turing GPUs. Only the summary engine was routed. It still misses hold on paths from its input ports and runs at 6.1~ns rather than 6.0~ns. All ASIC power numbers are vectorless, and the board numbers come from a single KV260. The propositions of \cref{sec:security} cover the page count only (\cref{sec:props} lists what they leave out), and our step time tests are weaker for \sys{} than for DiffKV. The rank engine has no overflow guard. On extreme float32 inputs, its outputs are NaN in both the C model and the RTL, and the two write different NaN bit patterns. Page presses have nothing to choose when a context is no longer than the pages they always keep.

\textbf{Conclusion.} When an eviction score reads only the page it ranks, deciding online gives the same result as deciding with hindsight. Each losing page then goes straight back to the allocator, with no copy and no way back. We proved this, used it to sort 14 scores into three classes, and measured the price of online decisions, up to 46.15 points for query-dependent presses and at most 1.54 for our block presses. A block table shared by all heads makes per-head eviction nearly useless, and one stationary score per page removes the problem. In vLLM, \sys{} frees about half of every context's pages, matches an independent reference on 99.64\% to 99.93\% of decisions, runs up to 1.68 times as many requests in the same memory, and raises output throughput by 1.17 to 1.39 times. Its scoring, eviction, and summary units are exact on a KV260, and after placement, the summary engine closes at 6.0~ns on Nangate45. Since no query is involved, the decision can be made wherever the page is stored, including host or pooled memory. The same property limits what memory use discloses. When eviction depends on content, the page count names the document and lets one input claim a larger share of the pool. With \sys{}, the page count depends solely on the prompt length, and buckets can hide that length at a cost we measured.

\begin{acks}
We used a generative AI tool (Claude, Anthropic) for literature search and debugging code. All authors checked all code, data, results and text and take full responsibility for this paper.
\end{acks}

\bibliographystyle{ACM-Reference-Format-CiteOrder}
\bibliography{refs}


\begin{thebibliography}{69}


\ifx \showCODEN    \undefined \def \showCODEN     #1{\unskip}     \fi
\ifx \showISBNx    \undefined \def \showISBNx     #1{\unskip}     \fi
\ifx \showISBNxiii \undefined \def \showISBNxiii  #1{\unskip}     \fi
\ifx \showISSN     \undefined \def \showISSN      #1{\unskip}     \fi
\ifx \showLCCN     \undefined \def \showLCCN      #1{\unskip}     \fi
\ifx \shownote     \undefined \def \shownote      #1{#1}          \fi
\ifx \showarticletitle \undefined \def \showarticletitle #1{#1}   \fi
\ifx \showURL      \undefined \def \showURL       {\relax}        \fi
\providecommand\bibfield[2]{#2}
\providecommand\bibinfo[2]{#2}
\providecommand\natexlab[1]{#1}
\providecommand\showeprint[2][]{arXiv:#2}
\makeatletter
\@ifundefined{NAT@parse@date}{}{\let\NAT@parse@date@orig\NAT@parse@date}
\@ifundefined{NAT@parse@date}{}{\def\NAT@parse@date#1#2#3#4#5#6@@{\NAT@parse@date@orig#1#2#3#4#5#6@@\def\NAT@tempyear{0000}\def\NAT@tempexlab{{?}}\ifx\NAT@year\NAT@tempyear\ifx\NAT@exlab\NAT@tempexlab\def\NAT@date{[n.\,d.]}\else\edef\NAT@date{[n.\,d.]\NAT@exlab}\fi\fi}}
\makeatother

\bibitem[Kwon et~al\mbox{.}(2023)]%
        {kwon2023vllm}
\bibfield{author}{\bibinfo{person}{Woosuk Kwon}, \bibinfo{person}{Zhuohan Li}, \bibinfo{person}{Siyuan Zhuang}, \bibinfo{person}{Ying Sheng}, \bibinfo{person}{Lianmin Zheng}, \bibinfo{person}{Cody~Hao Yu}, \bibinfo{person}{Joseph~E. Gonzalez}, \bibinfo{person}{Hao Zhang}, {and} \bibinfo{person}{Ion Stoica}.} \bibinfo{year}{2023}\natexlab{}.
\newblock \showarticletitle{Efficient Memory Management for Large Language Model Serving with {PagedAttention}}. In \bibinfo{booktitle}{\emph{Proceedings of the 29th Symposium on Operating Systems Principles (SOSP)}}.
\newblock


\bibitem[Zhang et~al\mbox{.}(2023)]%
        {zhang2023h2o}
\bibfield{author}{\bibinfo{person}{Zhenyu Zhang}, \bibinfo{person}{Ying Sheng}, \bibinfo{person}{Tianyi Zhou}, \bibinfo{person}{Tianlong Chen}, \bibinfo{person}{Lianmin Zheng}, \bibinfo{person}{Ruisi Cai}, \bibinfo{person}{Zhao Song}, \bibinfo{person}{Yuandong Tian}, \bibinfo{person}{Christopher R{\'e}}, \bibinfo{person}{Clark Barrett}, \bibinfo{person}{Zhangyang Wang}, {and} \bibinfo{person}{Beidi Chen}.} \bibinfo{year}{2023}\natexlab{}.
\newblock \showarticletitle{{H$_2$O}: Heavy-Hitter Oracle for Efficient Generative Inference of Large Language Models}. In \bibinfo{booktitle}{\emph{Advances in Neural Information Processing Systems (NeurIPS)}}.
\newblock


\bibitem[Li et~al\mbox{.}(2024)]%
        {li2024snapkv}
\bibfield{author}{\bibinfo{person}{Yuhong Li}, \bibinfo{person}{Yingbing Huang}, \bibinfo{person}{Bowen Yang}, \bibinfo{person}{Bharat Venkitesh}, \bibinfo{person}{Acyr Locatelli}, \bibinfo{person}{Hanchen Ye}, \bibinfo{person}{Tianle Cai}, \bibinfo{person}{Patrick Lewis}, {and} \bibinfo{person}{Deming Chen}.} \bibinfo{year}{2024}\natexlab{}.
\newblock \showarticletitle{{SnapKV}: {LLM} Knows What You Are Looking for before Generation}. In \bibinfo{booktitle}{\emph{Advances in Neural Information Processing Systems (NeurIPS)}}.
\newblock


\bibitem[Oren et~al\mbox{.}(2024)]%
        {oren2024tova}
\bibfield{author}{\bibinfo{person}{Matanel Oren}, \bibinfo{person}{Michael Hassid}, \bibinfo{person}{Nir Yarden}, \bibinfo{person}{Yossi Adi}, {and} \bibinfo{person}{Roy Schwartz}.} \bibinfo{year}{2024}\natexlab{}.
\newblock \showarticletitle{Transformers are Multi-State {RNNs}}. In \bibinfo{booktitle}{\emph{Proceedings of the Conference on Empirical Methods in Natural Language Processing (EMNLP)}}. \bibinfo{pages}{18724--18741}.
\newblock


\bibitem[Xiao et~al\mbox{.}(2024)]%
        {xiao2024streamingllm}
\bibfield{author}{\bibinfo{person}{Guangxuan Xiao}, \bibinfo{person}{Yuandong Tian}, \bibinfo{person}{Beidi Chen}, \bibinfo{person}{Song Han}, {and} \bibinfo{person}{Mike Lewis}.} \bibinfo{year}{2024}\natexlab{}.
\newblock \showarticletitle{Efficient Streaming Language Models with Attention Sinks}. In \bibinfo{booktitle}{\emph{International Conference on Learning Representations (ICLR)}}.
\newblock


\bibitem[Devoto et~al\mbox{.}(2024)]%
        {devoto2024l2norm}
\bibfield{author}{\bibinfo{person}{Alessio Devoto}, \bibinfo{person}{Yu Zhao}, \bibinfo{person}{Simone Scardapane}, {and} \bibinfo{person}{Pasquale Minervini}.} \bibinfo{year}{2024}\natexlab{}.
\newblock \showarticletitle{A Simple and Effective {$L_2$} Norm-Based Strategy for {KV} Cache Compression}. In \bibinfo{booktitle}{\emph{Proceedings of the Conference on Empirical Methods in Natural Language Processing (EMNLP)}}. \bibinfo{pages}{18476--18499}.
\newblock


\bibitem[Feng et~al\mbox{.}(2025)]%
        {feng2024adakv}
\bibfield{author}{\bibinfo{person}{Yuan Feng}, \bibinfo{person}{Junlin Lv}, \bibinfo{person}{Yukun Cao}, \bibinfo{person}{Xike Xie}, {and} \bibinfo{person}{S.~Kevin Zhou}.} \bibinfo{year}{2025}\natexlab{}.
\newblock \showarticletitle{{Ada-KV}: Optimizing {KV} Cache Eviction by Adaptive Budget Allocation for Efficient {LLM} Inference}. In \bibinfo{booktitle}{\emph{Advances in Neural Information Processing Systems (NeurIPS)}}.
\newblock


\bibitem[Park et~al\mbox{.}(2025)]%
        {park2025keydiff}
\bibfield{author}{\bibinfo{person}{Junyoung Park}, \bibinfo{person}{Dalton Jones}, \bibinfo{person}{Matthew~J. Morse}, \bibinfo{person}{Raghavv Goel}, \bibinfo{person}{Mingu Lee}, {and} \bibinfo{person}{Christopher Lott}.} \bibinfo{year}{2025}\natexlab{}.
\newblock \showarticletitle{{KeyDiff}: Key Similarity-Based {KV} Cache Eviction for Long-Context {LLM} Inference in Resource-Constrained Environments}. In \bibinfo{booktitle}{\emph{Advances in Neural Information Processing Systems (NeurIPS)}}.
\newblock


\bibitem[Devoto et~al\mbox{.}(2025)]%
        {devoto2025expectedattention}
\bibfield{author}{\bibinfo{person}{Alessio Devoto}, \bibinfo{person}{Maximilian Jeblick}, {and} \bibinfo{person}{Simon J{\'e}gou}.} \bibinfo{year}{2025}\natexlab{}.
\newblock \bibinfo{title}{Expected Attention: {KV} Cache Compression by Estimating Attention from Future Queries Distribution}.
\newblock \bibinfo{howpublished}{arXiv:2510.00636}.
\newblock


\bibitem[{NVIDIA}(2026)]%
        {kvpress}
\bibfield{author}{\bibinfo{person}{{NVIDIA}}.} \bibinfo{year}{2026}\natexlab{}.
\newblock \bibinfo{title}{kvpress: {LLM} {KV} Cache Compression Made Easy}.
\newblock \bibinfo{howpublished}{\url{https://github.com/NVIDIA/kvpress}}.
\newblock
\newblock
\shownote{Commit 7136c224, 5 Oct 2026}.


\bibitem[Shi and Gu(2026)]%
        {trustmass}
\bibfield{author}{\bibinfo{person}{Jack Shi} {and} \bibinfo{person}{Jerry Gu}.} \bibinfo{year}{2026}\natexlab{}.
\newblock \bibinfo{title}{Trust the Mass: Forced Weights in {KV}-Cache Eviction}.
\newblock \bibinfo{howpublished}{arXiv:2608.25230}.
\newblock


\bibitem[Zheng et~al\mbox{.}(2024)]%
        {zheng2024sglang}
\bibfield{author}{\bibinfo{person}{Lianmin Zheng}, \bibinfo{person}{Liangsheng Yin}, \bibinfo{person}{Zhiqiang Xie}, \bibinfo{person}{Chuyue Sun}, \bibinfo{person}{Jeff Huang}, \bibinfo{person}{Cody~Hao Yu}, \bibinfo{person}{Shiyi Cao}, \bibinfo{person}{Christos Kozyrakis}, \bibinfo{person}{Ion Stoica}, \bibinfo{person}{Joseph~E. Gonzalez}, \bibinfo{person}{Clark Barrett}, {and} \bibinfo{person}{Ying Sheng}.} \bibinfo{year}{2024}\natexlab{}.
\newblock \showarticletitle{{SGLang}: Efficient Execution of Structured Language Model Programs}. In \bibinfo{booktitle}{\emph{Advances in Neural Information Processing Systems (NeurIPS)}}.
\newblock


\bibitem[Ranjan(2026)]%
        {wakekv}
\bibfield{author}{\bibinfo{person}{Utkarsh Ranjan}.} \bibinfo{year}{2026}\natexlab{}.
\newblock \bibinfo{title}{{WakeKV}: Reactive, Reversible {KV} Residency for Heads That Change Their Minds}.
\newblock \bibinfo{howpublished}{arXiv:2610.02713}.
\newblock


\bibitem[Dao et~al\mbox{.}(2022)]%
        {dao2022flashattention}
\bibfield{author}{\bibinfo{person}{Tri Dao}, \bibinfo{person}{Daniel~Y. Fu}, \bibinfo{person}{Stefano Ermon}, \bibinfo{person}{Atri Rudra}, {and} \bibinfo{person}{Christopher R{\'e}}.} \bibinfo{year}{2022}\natexlab{}.
\newblock \showarticletitle{{FlashAttention}: Fast and Memory-Efficient Exact Attention with {IO}-Awareness}. In \bibinfo{booktitle}{\emph{Advances in Neural Information Processing Systems (NeurIPS)}}.
\newblock


\bibitem[Dao(2024)]%
        {dao2024flashattention2}
\bibfield{author}{\bibinfo{person}{Tri Dao}.} \bibinfo{year}{2024}\natexlab{}.
\newblock \showarticletitle{{FlashAttention-2}: Faster Attention with Better Parallelism and Work Partitioning}. In \bibinfo{booktitle}{\emph{International Conference on Learning Representations (ICLR)}}.
\newblock


\bibitem[Chitty-Venkata et~al\mbox{.}(2026)]%
        {pagedeviction}
\bibfield{author}{\bibinfo{person}{Krishna~Teja Chitty-Venkata}, \bibinfo{person}{Jie Ye}, \bibinfo{person}{Siddhisanket Raskar}, \bibinfo{person}{Anthony Kougkas}, \bibinfo{person}{Xian Sun}, \bibinfo{person}{Murali Emani}, \bibinfo{person}{Venkatram Vishwanath}, {and} \bibinfo{person}{Bogdan Nicolae}.} \bibinfo{year}{2026}\natexlab{}.
\newblock \showarticletitle{{PagedEviction}: Structured Block-wise {KV} Cache Pruning for Efficient Large Language Model Inference}. In \bibinfo{booktitle}{\emph{Findings of the Association for Computational Linguistics: EACL 2026}}. \bibinfo{pages}{3207--3218}.
\newblock


\bibitem[Bui et~al\mbox{.}(2026)]%
        {trimkv}
\bibfield{author}{\bibinfo{person}{Ngoc Bui}, \bibinfo{person}{Shubham Sharma}, \bibinfo{person}{Simran Lamba}, \bibinfo{person}{Saumitra Mishra}, {and} \bibinfo{person}{Rex Ying}.} \bibinfo{year}{2026}\natexlab{}.
\newblock \showarticletitle{Cache What Lasts: Token Retention for Memory-Bounded {KV} Cache in {LLMs}}. In \bibinfo{booktitle}{\emph{International Conference on Learning Representations (ICLR)}}.
\newblock
\newblock
\shownote{arXiv:2512.03324}.


\bibitem[Huang et~al\mbox{.}(2025)]%
        {locret}
\bibfield{author}{\bibinfo{person}{Yuxiang Huang}, \bibinfo{person}{Binhang Yuan}, \bibinfo{person}{Xu Han}, \bibinfo{person}{Chaojun Xiao}, {and} \bibinfo{person}{Zhiyuan Liu}.} \bibinfo{year}{2025}\natexlab{}.
\newblock \showarticletitle{{Locret}: Enhancing Eviction in Long-Context {LLM} Inference with Trained Retaining Heads on Consumer-Grade Devices}.
\newblock \bibinfo{journal}{\emph{Transactions on Machine Learning Research}} (\bibinfo{year}{2025}).
\newblock
\newblock
\shownote{arXiv:2410.01805}.


\bibitem[Liu et~al\mbox{.}(2025)]%
        {chunkkv}
\bibfield{author}{\bibinfo{person}{Xiang Liu}, \bibinfo{person}{Zhenheng Tang}, \bibinfo{person}{Peijie Dong}, \bibinfo{person}{Zeyu Li}, \bibinfo{person}{Yue Liu}, \bibinfo{person}{Bo Li}, \bibinfo{person}{Xuming Hu}, {and} \bibinfo{person}{Xiaowen Chu}.} \bibinfo{year}{2025}\natexlab{}.
\newblock \showarticletitle{{ChunkKV}: Semantic-Preserving {KV} Cache Compression for Efficient Long-Context {LLM} Inference}. In \bibinfo{booktitle}{\emph{Advances in Neural Information Processing Systems (NeurIPS)}}.
\newblock


\bibitem[Zhang et~al\mbox{.}(2026)]%
        {dropkv}
\bibfield{author}{\bibinfo{person}{Aozhong Zhang}, \bibinfo{person}{Selcuk Gurses}, \bibinfo{person}{Yanxia Deng}, \bibinfo{person}{Naigang Wang}, \bibinfo{person}{Chi-Chun Liu}, \bibinfo{person}{Davis Wertheimer}, \bibinfo{person}{Derrick Liu}, \bibinfo{person}{Xin Li}, \bibinfo{person}{Zi Yang}, \bibinfo{person}{Felix X.-F. Ye}, {and} \bibinfo{person}{Penghang Yin}.} \bibinfo{year}{2026}\natexlab{}.
\newblock \bibinfo{title}{{DropKV}: Decoupling Residual-Output Perturbation for Near-Optimal {KV}-Cache Eviction}.
\newblock \bibinfo{howpublished}{arXiv:2610.22130}.
\newblock


\bibitem[Liu et~al\mbox{.}(2024)]%
        {liu2024kivi}
\bibfield{author}{\bibinfo{person}{Zirui Liu}, \bibinfo{person}{Jiayi Yuan}, \bibinfo{person}{Hongye Jin}, \bibinfo{person}{Shaochen Zhong}, \bibinfo{person}{Zhaozhuo Xu}, \bibinfo{person}{Vladimir Braverman}, \bibinfo{person}{Beidi Chen}, {and} \bibinfo{person}{Xia Hu}.} \bibinfo{year}{2024}\natexlab{}.
\newblock \showarticletitle{{KIVI}: A Tuning-Free Asymmetric 2bit Quantization for {KV} Cache}. In \bibinfo{booktitle}{\emph{Proceedings of the 41st International Conference on Machine Learning (ICML)}} \emph{(\bibinfo{series}{PMLR}, Vol.~\bibinfo{volume}{235})}. \bibinfo{pages}{32332--32344}.
\newblock


\bibitem[{Llama Team, AI @ Meta}(2024)]%
        {llama3}
\bibfield{author}{\bibinfo{person}{{Llama Team, AI @ Meta}}.} \bibinfo{year}{2024}\natexlab{}.
\newblock \bibinfo{title}{The {Llama} 3 Herd of Models}.
\newblock \bibinfo{howpublished}{arXiv:2407.21783}.
\newblock


\bibitem[{Qwen Team}(2025)]%
        {qwen3}
\bibfield{author}{\bibinfo{person}{{Qwen Team}}.} \bibinfo{year}{2025}\natexlab{}.
\newblock \bibinfo{title}{{Qwen3} Technical Report}.
\newblock \bibinfo{howpublished}{arXiv:2505.09388}.
\newblock


\bibitem[Radford et~al\mbox{.}(2019)]%
        {radford2019gpt2}
\bibfield{author}{\bibinfo{person}{Alec Radford}, \bibinfo{person}{Jeffrey Wu}, \bibinfo{person}{Rewon Child}, \bibinfo{person}{David Luan}, \bibinfo{person}{Dario Amodei}, {and} \bibinfo{person}{Ilya Sutskever}.} \bibinfo{year}{2019}\natexlab{}.
\newblock \bibinfo{booktitle}{\emph{Language Models are Unsupervised Multitask Learners}}.
\newblock \bibinfo{type}{{T}echnical {R}eport}. \bibinfo{institution}{OpenAI}.
\newblock


\bibitem[{Qwen Team}(2024)]%
        {qwen25}
\bibfield{author}{\bibinfo{person}{{Qwen Team}}.} \bibinfo{year}{2024}\natexlab{}.
\newblock \bibinfo{title}{{Qwen2.5} Technical Report}.
\newblock \bibinfo{howpublished}{arXiv:2412.15115}.
\newblock


\bibitem[Hsieh et~al\mbox{.}(2024)]%
        {hsieh2024ruler}
\bibfield{author}{\bibinfo{person}{Cheng-Ping Hsieh}, \bibinfo{person}{Simeng Sun}, \bibinfo{person}{Samuel Kriman}, \bibinfo{person}{Shantanu Acharya}, \bibinfo{person}{Dima Rekesh}, \bibinfo{person}{Fei Jia}, \bibinfo{person}{Yang Zhang}, {and} \bibinfo{person}{Boris Ginsburg}.} \bibinfo{year}{2024}\natexlab{}.
\newblock \showarticletitle{{RULER}: What's the Real Context Size of Your Long-Context Language Models?}. In \bibinfo{booktitle}{\emph{Conference on Language Modeling (COLM)}}.
\newblock


\bibitem[Bai et~al\mbox{.}(2024)]%
        {bai2024longbench}
\bibfield{author}{\bibinfo{person}{Yushi Bai}, \bibinfo{person}{Xin Lv}, \bibinfo{person}{Jiajie Zhang}, \bibinfo{person}{Hongchang Lyu}, \bibinfo{person}{Jiankai Tang}, \bibinfo{person}{Zhidian Huang}, \bibinfo{person}{Zhengxiao Du}, \bibinfo{person}{Xiao Liu}, \bibinfo{person}{Aohan Zeng}, \bibinfo{person}{Lei Hou}, \bibinfo{person}{Yuxiao Dong}, \bibinfo{person}{Jie Tang}, {and} \bibinfo{person}{Juanzi Li}.} \bibinfo{year}{2024}\natexlab{}.
\newblock \showarticletitle{{LongBench}: A Bilingual, Multitask Benchmark for Long Context Understanding}. In \bibinfo{booktitle}{\emph{Proceedings of the 62nd Annual Meeting of the Association for Computational Linguistics (ACL)}}. \bibinfo{pages}{3119--3137}.
\newblock


\bibitem[Wolf(0000)]%
        {yosys}
\bibfield{author}{\bibinfo{person}{Claire Wolf}.} \bibinfo{year}{[n.\,d.]}\natexlab{}.
\newblock \bibinfo{title}{Yosys Open {SYnthesis} Suite}.
\newblock \bibinfo{howpublished}{\url{https://yosyshq.net/yosys/}}.
\newblock


\bibitem[{The OpenROAD Project}(0000)]%
        {openroad}
\bibfield{author}{\bibinfo{person}{{The OpenROAD Project}}.} \bibinfo{year}{[n.\,d.]}\natexlab{}.
\newblock \bibinfo{title}{{OpenROAD}}.
\newblock \bibinfo{howpublished}{\url{https://github.com/The-OpenROAD-Project/OpenROAD}}.
\newblock


\bibitem[{Nangate Inc.}(0000)]%
        {nangate45}
\bibfield{author}{\bibinfo{person}{{Nangate Inc.}}} \bibinfo{year}{[n.\,d.]}\natexlab{}.
\newblock \bibinfo{title}{{Nangate} 45nm Open Cell Library ({FreePDK45})}.
\newblock \bibinfo{howpublished}{Released with Si2, \url{https://si2.org/open-cell-and-free-pdk-libraries/}}.
\newblock


\bibitem[{Gemma Team}(2024)]%
        {gemma2}
\bibfield{author}{\bibinfo{person}{{Gemma Team}}.} \bibinfo{year}{2024}\natexlab{}.
\newblock \bibinfo{title}{Gemma 2: Improving Open Language Models at a Practical Size}.
\newblock \bibinfo{howpublished}{arXiv:2408.00118}.
\newblock


\bibitem[{OpenAI}(2025)]%
        {gptoss}
\bibfield{author}{\bibinfo{person}{{OpenAI}}.} \bibinfo{year}{2025}\natexlab{}.
\newblock \bibinfo{title}{gpt-oss-120b \& gpt-oss-20b Model Card}.
\newblock \bibinfo{howpublished}{arXiv:2508.10925}.
\newblock


\bibitem[Zuo et~al\mbox{.}(2025)]%
        {falconh1}
\bibfield{author}{\bibinfo{person}{Jingwei Zuo}, \bibinfo{person}{Maksim Velikanov}, \bibinfo{person}{Ilyas Chahed}, \bibinfo{person}{Younes Belkada}, \bibinfo{person}{Dhia~Eddine Rhayem}, \bibinfo{person}{Guillaume Kunsch}, \bibinfo{person}{Hakim Hacid}, {et~al\mbox{.}}} \bibinfo{year}{2025}\natexlab{}.
\newblock \bibinfo{title}{Falcon-H1: A Family of Hybrid-Head Language Models Redefining Efficiency and Performance}.
\newblock \bibinfo{howpublished}{arXiv:2507.22448}.
\newblock


\bibitem[Qiu et~al\mbox{.}(2025)]%
        {gatedattn}
\bibfield{author}{\bibinfo{person}{Zihan Qiu}, \bibinfo{person}{Zekun Wang}, \bibinfo{person}{Bo Zheng}, \bibinfo{person}{Zeyu Huang}, \bibinfo{person}{Kaiyue Wen}, \bibinfo{person}{Songlin Yang}, \bibinfo{person}{Rui Men}, \bibinfo{person}{Le Yu}, \bibinfo{person}{Fei Huang}, \bibinfo{person}{Suozhi Huang}, \bibinfo{person}{Dayiheng Liu}, \bibinfo{person}{Jingren Zhou}, {and} \bibinfo{person}{Junyang Lin}.} \bibinfo{year}{2025}\natexlab{}.
\newblock \showarticletitle{Gated Attention for Large Language Models: Non-linearity, Sparsity, and Attention-Sink-Free}. In \bibinfo{booktitle}{\emph{Advances in Neural Information Processing Systems (NeurIPS)}}.
\newblock


\bibitem[Kim et~al\mbox{.}(2025)]%
        {kvzip}
\bibfield{author}{\bibinfo{person}{Jang-Hyun Kim}, \bibinfo{person}{Jinuk Kim}, \bibinfo{person}{Sangwoo Kwon}, \bibinfo{person}{Jae~W. Lee}, \bibinfo{person}{Sangdoo Yun}, {and} \bibinfo{person}{Hyun~Oh Song}.} \bibinfo{year}{2025}\natexlab{}.
\newblock \showarticletitle{KVzip: Query-Agnostic KV Cache Compression with Context Reconstruction}. In \bibinfo{booktitle}{\emph{Advances in Neural Information Processing Systems (NeurIPS)}}.
\newblock


\bibitem[Park et~al\mbox{.}(2026)]%
        {valuediff}
\bibfield{author}{\bibinfo{person}{Junyoung Park}, \bibinfo{person}{Jungwook Choi}, {and} \bibinfo{person}{Mingu Lee}.} \bibinfo{year}{2026}\natexlab{}.
\newblock \bibinfo{title}{{ValueDiff}: Value-Geometric {KV} Cache Eviction for Sink-Suppressed {LLMs}}.
\newblock \bibinfo{howpublished}{arXiv:2609.23314}.
\newblock


\bibitem[{NVIDIA Corporation}(2018)]%
        {nvidiaturing}
\bibfield{author}{\bibinfo{person}{{NVIDIA Corporation}}.} \bibinfo{year}{2018}\natexlab{}.
\newblock \bibinfo{booktitle}{\emph{{NVIDIA} {Turing} {GPU} Architecture}}.
\newblock \bibinfo{type}{{T}echnical {R}eport} WP-09183-001\_v01. \bibinfo{institution}{NVIDIA}.
\newblock
\newblock
\shownote{RTX 2080 Ti bandwidth 616~GB/s}.


\bibitem[Ampavatina and Eirinaki(2026)]%
        {ampavatina2026agents}
\bibfield{author}{\bibinfo{person}{Hriday Ampavatina} {and} \bibinfo{person}{Magdalini Eirinaki}.} \bibinfo{year}{2026}\natexlab{}.
\newblock \bibinfo{title}{Evaluating {KV}-Cache Eviction Policies for {LLM} Agents: The Effect on the Shared System Prompt}.
\newblock \bibinfo{howpublished}{arXiv:2612.00909}.
\newblock


\bibitem[Hauser(2019)]%
        {hardfloat}
\bibfield{author}{\bibinfo{person}{John~R. Hauser}.} \bibinfo{year}{2019}\natexlab{}.
\newblock \bibinfo{title}{Berkeley {HardFloat}, Release 1}.
\newblock \bibinfo{howpublished}{\url{http://www.jhauser.us/arithmetic/HardFloat.html}}.
\newblock


\bibitem[Song et~al\mbox{.}(2026)]%
        {crossgpu}
\bibfield{author}{\bibinfo{person}{Wei Song}, \bibinfo{person}{Yuxin Cao}, \bibinfo{person}{Christy~Jie Liang}, \bibinfo{person}{Xi Zheng}, \bibinfo{person}{Leo~Yu Zhang}, {and} \bibinfo{person}{Xiao Cheng}.} \bibinfo{year}{2026}\natexlab{}.
\newblock \bibinfo{title}{A Footprint-Sensitive Cross-{GPU} Timing Channel Through the Shared Host Memory Subsystem}.
\newblock \bibinfo{howpublished}{arXiv:2611.27115}.
\newblock


\bibitem[Huang et~al\mbox{.}(2021)]%
        {govreport}
\bibfield{author}{\bibinfo{person}{Luyang Huang}, \bibinfo{person}{Shuyang Cao}, \bibinfo{person}{Nikolaus Parulian}, \bibinfo{person}{Heng Ji}, {and} \bibinfo{person}{Lu Wang}.} \bibinfo{year}{2021}\natexlab{}.
\newblock \showarticletitle{Efficient Attentions for Long Document Summarization}. In \bibinfo{booktitle}{\emph{Proceedings of the 2021 Conference of the North American Chapter of the Association for Computational Linguistics: Human Language Technologies (NAACL)}}. \bibinfo{pages}{1419--1436}.
\newblock


\bibitem[Hendrycks et~al\mbox{.}(2021)]%
        {cuad}
\bibfield{author}{\bibinfo{person}{Dan Hendrycks}, \bibinfo{person}{Collin Burns}, \bibinfo{person}{Anya Chen}, {and} \bibinfo{person}{Spencer Ball}.} \bibinfo{year}{2021}\natexlab{}.
\newblock \showarticletitle{{CUAD}: An Expert-Annotated {NLP} Dataset for Legal Contract Review}. In \bibinfo{booktitle}{\emph{Proceedings of the Neural Information Processing Systems Track on Datasets and Benchmarks}}.
\newblock


\bibitem[Cohan et~al\mbox{.}(2018)]%
        {cohan2018arxiv}
\bibfield{author}{\bibinfo{person}{Arman Cohan}, \bibinfo{person}{Franck Dernoncourt}, \bibinfo{person}{Doo~Soon Kim}, \bibinfo{person}{Trung Bui}, \bibinfo{person}{Seokhwan Kim}, \bibinfo{person}{Walter Chang}, {and} \bibinfo{person}{Nazli Goharian}.} \bibinfo{year}{2018}\natexlab{}.
\newblock \showarticletitle{A Discourse-Aware Attention Model for Abstractive Summarization of Long Documents}. In \bibinfo{booktitle}{\emph{Proceedings of the 2018 Conference of the North American Chapter of the Association for Computational Linguistics: Human Language Technologies (NAACL), Volume 2 (Short Papers)}}. \bibinfo{pages}{615--621}.
\newblock


\bibitem[Zhang et~al\mbox{.}(2025)]%
        {diffkv}
\bibfield{author}{\bibinfo{person}{Yanqi Zhang}, \bibinfo{person}{Yuwei Hu}, \bibinfo{person}{Runyuan Zhao}, \bibinfo{person}{John C.~S. Lui}, {and} \bibinfo{person}{Haibo Chen}.} \bibinfo{year}{2025}\natexlab{}.
\newblock \showarticletitle{{DiffKV}: Differentiated Memory Management for Large Language Models with Parallel {KV} Compaction}. In \bibinfo{booktitle}{\emph{Proceedings of the 31st ACM Symposium on Operating Systems Principles (SOSP)}}.
\newblock
\href{https://doi.org/10.1145/3731569.3764810}{doi:\nolinkurl{10.1145/3731569.3764810}}


\bibitem[Rehg(2024)]%
        {kvcompress}
\bibfield{author}{\bibinfo{person}{Isaac Rehg}.} \bibinfo{year}{2024}\natexlab{}.
\newblock \bibinfo{title}{{KV-Compress}: Paged {KV}-Cache Compression with Variable Compression Rates per Attention Head}.
\newblock \bibinfo{howpublished}{arXiv:2410.00161}.
\newblock


\bibitem[Wang et~al\mbox{.}(2026)]%
        {latencydos}
\bibfield{author}{\bibinfo{person}{Tianyi Wang}, \bibinfo{person}{Huawei Fan}, \bibinfo{person}{Yuanchao Shu}, \bibinfo{person}{Peng Cheng}, {and} \bibinfo{person}{Cong Wang}.} \bibinfo{year}{2026}\natexlab{}.
\newblock \bibinfo{title}{Rethinking Latency Denial-of-Service: Attacking the {LLM} Serving Framework, Not the Model}.
\newblock \bibinfo{howpublished}{arXiv:2602.07878}.
\newblock


\bibitem[Patel et~al\mbox{.}(2024)]%
        {splitwise}
\bibfield{author}{\bibinfo{person}{Pratyush Patel}, \bibinfo{person}{Esha Choukse}, \bibinfo{person}{Chaojie Zhang}, \bibinfo{person}{Aashaka Shah}, \bibinfo{person}{{\'I}{\~n}igo Goiri}, \bibinfo{person}{Saeed Maleki}, {and} \bibinfo{person}{Ricardo Bianchini}.} \bibinfo{year}{2024}\natexlab{}.
\newblock \showarticletitle{Splitwise: Efficient Generative {LLM} Inference Using Phase Splitting}. In \bibinfo{booktitle}{\emph{Proceedings of the 51st ACM/IEEE Annual International Symposium on Computer Architecture (ISCA)}}. \bibinfo{pages}{118--132}.
\newblock


\bibitem[Wang et~al\mbox{.}(2025)]%
        {burstgpt}
\bibfield{author}{\bibinfo{person}{Yuxin Wang}, \bibinfo{person}{Yuhan Chen}, \bibinfo{person}{Zeyu Li}, \bibinfo{person}{Xueze Kang}, \bibinfo{person}{Yuchu Fang}, \bibinfo{person}{Yeju Zhou}, \bibinfo{person}{Yang Zheng}, \bibinfo{person}{Zhenheng Tang}, \bibinfo{person}{Xin He}, \bibinfo{person}{Rui Guo}, \bibinfo{person}{Xin Wang}, \bibinfo{person}{Qiang Wang}, \bibinfo{person}{Amelie~Chi Zhou}, {and} \bibinfo{person}{Xiaowen Chu}.} \bibinfo{year}{2025}\natexlab{}.
\newblock \showarticletitle{{BurstGPT}: A Real-World Workload Dataset to Optimize {LLM} Serving Systems}. In \bibinfo{booktitle}{\emph{Proceedings of the 31st ACM SIGKDD Conference on Knowledge Discovery and Data Mining (KDD)}}.
\newblock
\newblock
\shownote{arXiv:2401.17644}.


\bibitem[Chen et~al\mbox{.}(2026)]%
        {pitfalls}
\bibfield{author}{\bibinfo{person}{Alex Chen}, \bibinfo{person}{Renato Geh}, \bibinfo{person}{Aditya Grover}, \bibinfo{person}{Guy~Van den Broeck}, {and} \bibinfo{person}{Daniel~Mingyi Israel}.} \bibinfo{year}{2026}\natexlab{}.
\newblock \showarticletitle{The Pitfalls of {KV} Cache Compression}. In \bibinfo{booktitle}{\emph{Proceedings of the 64th Annual Meeting of the Association for Computational Linguistics (ACL), Volume 1: Long Papers}}. \bibinfo{pages}{41530--41553}.
\newblock


\bibitem[Yi et~al\mbox{.}(2025)]%
        {bipia}
\bibfield{author}{\bibinfo{person}{Jingwei Yi}, \bibinfo{person}{Yueqi Xie}, \bibinfo{person}{Bin Zhu}, \bibinfo{person}{Emre Kiciman}, \bibinfo{person}{Guangzhong Sun}, \bibinfo{person}{Xing Xie}, {and} \bibinfo{person}{Fangzhao Wu}.} \bibinfo{year}{2025}\natexlab{}.
\newblock \showarticletitle{Benchmarking and Defending Against Indirect Prompt Injection Attacks on Large Language Models}. In \bibinfo{booktitle}{\emph{Proceedings of the 31st ACM SIGKDD Conference on Knowledge Discovery and Data Mining (KDD)}}.
\newblock
\href{https://doi.org/10.1145/3690624.3709179}{doi:\nolinkurl{10.1145/3690624.3709179}}


\bibitem[Zhou et~al\mbox{.}(2023)]%
        {ifeval}
\bibfield{author}{\bibinfo{person}{Jeffrey Zhou}, \bibinfo{person}{Tianjian Lu}, \bibinfo{person}{Swaroop Mishra}, \bibinfo{person}{Siddhartha Brahma}, \bibinfo{person}{Sujoy Basu}, \bibinfo{person}{Yi Luan}, \bibinfo{person}{Denny Zhou}, {and} \bibinfo{person}{Le Hou}.} \bibinfo{year}{2023}\natexlab{}.
\newblock \bibinfo{title}{Instruction-Following Evaluation for Large Language Models}.
\newblock \bibinfo{howpublished}{arXiv:2311.07911}.
\newblock


\bibitem[Zuppiger et~al\mbox{.}(2026)]%
        {turboturtle}
\bibfield{author}{\bibinfo{person}{Denis Zuppiger}, \bibinfo{person}{Katharina Ceesay-Seitz}, \bibinfo{person}{Jiahui Xu}, \bibinfo{person}{Lana Josipovi{\'c}}, {and} \bibinfo{person}{Kaveh Razavi}.} \bibinfo{year}{2026}\natexlab{}.
\newblock \bibinfo{title}{It's About Time: Detecting Timing Side-Channel Vulnerabilities in High-Level Synthesis Designs}.
\newblock \bibinfo{howpublished}{Zenodo record, doi:10.5281/zenodo.20754126}.
\newblock


\bibitem[Abu~Bakar(2026)]%
        {abubakar2026contention}
\bibfield{author}{\bibinfo{person}{Rana Abu~Bakar}.} \bibinfo{year}{2026}\natexlab{}.
\newblock \bibinfo{title}{Characterizing Contention-Induced Reliability Collapse in {KV}-Cache Timing Side Channels for Multi-Tenant {LLM} Serving}.
\newblock \bibinfo{howpublished}{arXiv:2609.06853}.
\newblock


\bibitem[Liu et~al\mbox{.}(2023)]%
        {liu2023scissorhands}
\bibfield{author}{\bibinfo{person}{Zichang Liu}, \bibinfo{person}{Aditya Desai}, \bibinfo{person}{Fangshuo Liao}, \bibinfo{person}{Weitao Wang}, \bibinfo{person}{Victor Xie}, \bibinfo{person}{Zhaozhuo Xu}, \bibinfo{person}{Anastasios Kyrillidis}, {and} \bibinfo{person}{Anshumali Shrivastava}.} \bibinfo{year}{2023}\natexlab{}.
\newblock \showarticletitle{Scissorhands: Exploiting the Persistence of Importance Hypothesis for {LLM} {KV} Cache Compression at Test Time}. In \bibinfo{booktitle}{\emph{Advances in Neural Information Processing Systems (NeurIPS)}}.
\newblock


\bibitem[Yadla(2026)]%
        {normguided}
\bibfield{author}{\bibinfo{person}{Prasanth Yadla}.} \bibinfo{year}{2026}\natexlab{}.
\newblock \showarticletitle{Norm-Guided {KV}-Cache Eviction for Memory-Efficient Reasoning}. In \bibinfo{booktitle}{\emph{ICLR 2026 Workshop on Memory for LLM-Based Agentic Systems (MemAgents)}}.
\newblock


\bibitem[Gao et~al\mbox{.}(2026)]%
        {gao2026vtoken}
\bibfield{author}{\bibinfo{person}{Yuanhang Gao}, \bibinfo{person}{Xiangrui Yang}, \bibinfo{person}{Yuanfeng Chen}, \bibinfo{person}{Hongjia Chen}, \bibinfo{person}{Qianru Lv}, \bibinfo{person}{Wenfei Wu}, {and} \bibinfo{person}{Dongsheng Li}.} \bibinfo{year}{2026}\natexlab{}.
\newblock \bibinfo{title}{{vToken}: Token-Level Virtualization for Reclaimable {KV} Caches}.
\newblock \bibinfo{howpublished}{arXiv:2608.13263}.
\newblock


\bibitem[Gu et~al\mbox{.}(2026)]%
        {gatingkv}
\bibfield{author}{\bibinfo{person}{Hao Gu}, \bibinfo{person}{Xintong Yang}, \bibinfo{person}{Zhiwei Li}, \bibinfo{person}{Lei Zhu}, \bibinfo{person}{Jian Yang}, \bibinfo{person}{Qiyuan Zhu}, \bibinfo{person}{Dezhi Li}, \bibinfo{person}{Jingyuan Zhang}, \bibinfo{person}{Zhizhuo Kou}, \bibinfo{person}{Hao Wang}, \bibinfo{person}{Bei Liu}, \bibinfo{person}{Jiacheng Liu}, {and} \bibinfo{person}{Sirui Han}.} \bibinfo{year}{2026}\natexlab{}.
\newblock \bibinfo{title}{The Gating Mechanism of KV Cache Eviction}.
\newblock \bibinfo{howpublished}{arXiv:2611.07605}.
\newblock


\bibitem[Tang et~al\mbox{.}(2024)]%
        {tang2024quest}
\bibfield{author}{\bibinfo{person}{Jiaming Tang}, \bibinfo{person}{Yilong Zhao}, \bibinfo{person}{Kan Zhu}, \bibinfo{person}{Guangxuan Xiao}, \bibinfo{person}{Baris Kasikci}, {and} \bibinfo{person}{Song Han}.} \bibinfo{year}{2024}\natexlab{}.
\newblock \showarticletitle{{Quest}: Query-Aware Sparsity for Efficient Long-Context {LLM} Inference}. In \bibinfo{booktitle}{\emph{Proceedings of the 41st International Conference on Machine Learning (ICML)}} \emph{(\bibinfo{series}{PMLR}, Vol.~\bibinfo{volume}{235})}. \bibinfo{pages}{47901--47911}.
\newblock


\bibitem[S.(2026)]%
        {pageentrokv}
\bibfield{author}{\bibinfo{person}{Inbasekaran S.}} \bibinfo{year}{2026}\natexlab{}.
\newblock \bibinfo{title}{{Page-EntroKV}: Hardware-Aligned, Entropy-Weighted {KV}-Cache Eviction under Grouped-Query Attention}.
\newblock \bibinfo{howpublished}{arXiv:2610.03135}.
\newblock


\bibitem[Haverbeck et~al\mbox{.}(2026)]%
        {riskkv}
\bibfield{author}{\bibinfo{person}{Lukas Haverbeck}, \bibinfo{person}{Carmen~Amo Alonso}, \bibinfo{person}{Andres~Felipe Posada-Moreno}, \bibinfo{person}{Sebastian Trimpe}, {and} \bibinfo{person}{Marco Pavone}.} \bibinfo{year}{2026}\natexlab{}.
\newblock \bibinfo{title}{The Risk of {KV} Cache Compression}.
\newblock \bibinfo{howpublished}{arXiv:2607.01520}.
\newblock


\bibitem[{NVIDIA}(2026)]%
        {trtllmkv}
\bibfield{author}{\bibinfo{person}{{NVIDIA}}.} \bibinfo{year}{2026}\natexlab{}.
\newblock \bibinfo{title}{{TensorRT-LLM}: {KV} Cache Compression}.
\newblock \bibinfo{howpublished}{\url{https://nvidia.github.io/TensorRT-LLM/latest/features/kv-cache-compression.html}}.
\newblock
\newblock
\shownote{Documentation, read 26 Oct 2026}.


\bibitem[Kim et~al\mbox{.}(2026)]%
        {tangram}
\bibfield{author}{\bibinfo{person}{Hyungmin Kim}, \bibinfo{person}{Minsoo Kim}, \bibinfo{person}{Hongseok Kim}, {and} \bibinfo{person}{Jungwook Choi}.} \bibinfo{year}{2026}\natexlab{}.
\newblock \bibinfo{title}{Tangram: Unlocking Non-Uniform {KV} Cache Compression for Efficient Multi-turn {LLM} Serving}.
\newblock \bibinfo{howpublished}{arXiv:2606.06302}.
\newblock


\bibitem[{nvbfalk}(2026)]%
        {vllmpr53871}
\bibfield{author}{\bibinfo{person}{{nvbfalk}}.} \bibinfo{year}{2026}\natexlab{}.
\newblock \bibinfo{title}{[{Core}] {KV} cache: block-range eviction for live requests}.
\newblock \bibinfo{howpublished}{vLLM pull request 53871, \url{https://github.com/vllm-project/vllm/pull/53871}}.
\newblock


\bibitem[Wang et~al\mbox{.}(2021)]%
        {wang2021spatten}
\bibfield{author}{\bibinfo{person}{Hanrui Wang}, \bibinfo{person}{Zhekai Zhang}, {and} \bibinfo{person}{Song Han}.} \bibinfo{year}{2021}\natexlab{}.
\newblock \showarticletitle{{SpAtten}: Efficient Sparse Attention Architecture with Cascade Token and Head Pruning}. In \bibinfo{booktitle}{\emph{IEEE International Symposium on High-Performance Computer Architecture (HPCA)}}.
\newblock


\bibitem[Zhao et~al\mbox{.}(2024)]%
        {alisa}
\bibfield{author}{\bibinfo{person}{Youpeng Zhao}, \bibinfo{person}{Di Wu}, {and} \bibinfo{person}{Jun Wang}.} \bibinfo{year}{2024}\natexlab{}.
\newblock \showarticletitle{{ALISA}: Accelerating Large Language Model Inference via Sparsity-Aware {KV} Caching}. In \bibinfo{booktitle}{\emph{Proceedings of the 51st ACM/IEEE Annual International Symposium on Computer Architecture (ISCA)}}. \bibinfo{pages}{1005--1017}.
\newblock


\bibitem[Xia and Zhang(2025)]%
        {kelle}
\bibfield{author}{\bibinfo{person}{Tianhua Xia} {and} \bibinfo{person}{Sai~Qian Zhang}.} \bibinfo{year}{2025}\natexlab{}.
\newblock \showarticletitle{Kelle: Co-design {KV} Caching and {eDRAM} for Efficient {LLM} Serving in Edge Computing}. In \bibinfo{booktitle}{\emph{Proceedings of the 58th IEEE/ACM International Symposium on Microarchitecture (MICRO)}}.
\newblock
\newblock
\shownote{arXiv:2510.16040}.


\bibitem[Fang et~al\mbox{.}(2026)]%
        {hikv}
\bibfield{author}{\bibinfo{person}{Chao Fang}, \bibinfo{person}{Jun Yin}, \bibinfo{person}{Man Shi}, {and} \bibinfo{person}{Marian Verhelst}.} \bibinfo{year}{2026}\natexlab{}.
\newblock \bibinfo{title}{{HiKV}: Hierarchical Importance-Aware {KV} Cache with Hardware Acceleration for {LLM} Decoding}.
\newblock \bibinfo{howpublished}{arXiv:2607.22389}.
\newblock


\bibitem[Wu et~al\mbox{.}(2025)]%
        {promptpeek}
\bibfield{author}{\bibinfo{person}{Guanlong Wu}, \bibinfo{person}{Zheng Zhang}, \bibinfo{person}{Yao Zhang}, \bibinfo{person}{Weili Wang}, \bibinfo{person}{Jianyu Niu}, \bibinfo{person}{Ye Wu}, {and} \bibinfo{person}{Yinqian Zhang}.} \bibinfo{year}{2025}\natexlab{}.
\newblock \showarticletitle{I Know What You Asked: Prompt Leakage via {KV}-Cache Sharing in Multi-Tenant {LLM} Serving}. In \bibinfo{booktitle}{\emph{Network and Distributed System Security Symposium (NDSS)}}.
\newblock


\bibitem[Duong et~al\mbox{.}(2026)]%
        {nexus}
\bibfield{author}{\bibinfo{person}{Duc Duong}, \bibinfo{person}{Hoang Anh~Duy Le}, \bibinfo{person}{Jianwen Xie}, \bibinfo{person}{Anshumali Shrivastava}, {and} \bibinfo{person}{Zhaozhuo Xu}.} \bibinfo{year}{2026}\natexlab{}.
\newblock \bibinfo{title}{Forget Without Compromise: Nexus Sampling for Streaming {KV}-Cache Eviction Under Fixed Budgets}.
\newblock \bibinfo{howpublished}{arXiv:2606.23961}.
\newblock


\end{thebibliography}

\end{document}